%% file: main.tex
\documentclass[11pt]{article}
\usepackage[preprint]{acl}
\usepackage{times,latexsym}
\usepackage[T1]{fontenc}
\usepackage[utf8]{inputenc}
\usepackage{microtype,inconsolata,graphicx,booktabs,amsmath,amssymb,xspace,array}
\usepackage[table]{xcolor}
\newcommand{\CONT}{\texttt{<CONTINUE>}\xspace}
\newcommand{\REO}{\texttt{<REORIENT>}\xspace}
\newcommand{\bench}{FlexBench\xspace}
\newcommand{\model}{FlexVLMs\xspace}
\newcommand{\Fold}{F_{\text{old}}}
\newcommand{\Fnew}{F_{\text{new}}}
\newcommand{\Hpre}{H_{\text{prefix}}}
\title{FlexVLMs: Vision-Grounded Flexible Generation of VLMs in Dynamic Environments}
\author{
  \textbf{Yi Zhao\textsuperscript{1,2}},
  \textbf{Minhao Ling\textsuperscript{1}},
  \textbf{Yuqi Huang\textsuperscript{1}},
  \textbf{Zhaoyu Fan\textsuperscript{1}},
  \textbf{Weiran Guo\textsuperscript{2}}, \\
  \textbf{Yuchen Cao\textsuperscript{2}},
  \textbf{Junhong Liu\textsuperscript{2}},
  \textbf{Jialian Li\textsuperscript{2,}\thanks{Corresponding authors.}},
  \textbf{Jing Li\textsuperscript{1,}\footnotemark[1]},
  \textbf{Yixiao Ge\textsuperscript{2}} \\[4pt]
  \textsuperscript{1}The Hong Kong Polytechnic University \quad
  \textsuperscript{2}XPENG Robotics \\[2pt]
  \small\texttt{yi-yi-yi.zhao@connect.polyu.hk, 
  lijl42@xiaopeng.com, jing-amelia.li@polyu.edu.hk}
}
\begin{document}
\maketitle
\input{section/0_abstract}
\input{section/1_introduction}
\input{section/2_related_work}
\input{section/3_capability_and_task}
\input{section/4_benchmark}
\input{section/5_models}
\input{section/6_experiments}

\input{section/7_conclusion}
\bibliography{custom}
\input{section/8_appendix}

\end{document}

%% file: section/0_abstract.tex
\begin{abstract}
Vision-language models (VLMs) increasingly describe live scenes for embodied agents and visual assistants.
Conventional VLM interaction assumes a static environment within each model turn, risking stale responses as the world changes.
Streaming VLMs mainly learn \emph{when} to speak in short utterances, while external controllers create a \emph{capability inversion}: weaker modules govern stronger VLMs.
Inspired by human cognitive flexibility, we define \textbf{response flexibility}: promptly adapting ongoing generation to relevant environmental changes while maintaining continuity otherwise.
We operationalize it as flexible generation (\textbf{FlexGen}) and introduce \textbf{\bench} to evaluate timely reorientation and appropriate continuation.
All ten baseline VLMs, including Gemini-3.5-Flash, exhibit \textit{generation inertia}, with timely reorientation rates below 10\%.
To mitigate it, we develop \textbf{\model} (4B, 9B, 27B) via supervised warm-up followed by on-policy distillation from a teacher with training-only access to privileged action and event hints.
\model reach 74.06--79.81\% timely reorientation on \bench-Main while continuing appropriately on 93.43--95.33\% of pre-event controls, and up to 24.55\% on out-of-domain \bench-EgoBlind,
versus 8.98\% for the best baseline.
Code and data are available at \url{https://github.com/xpeng-robotics/FlexVLMs}.
\end{abstract}

%% file: section/1_introduction.tex
\section{Introduction}
\label{sec:intro}

\begin{figure}[t]
\centering
\includegraphics[width=\columnwidth]{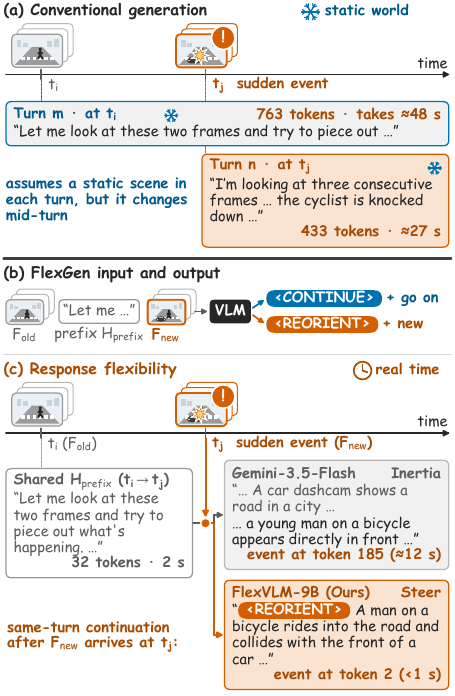}
\caption{\textbf{Task illustration of flexible generation (FlexGen).} Time estimates assume 16 tokens/s.}
\label{fig:teaser}
\vspace{-6mm}
\end{figure}

Vision-language models (VLMs) increasingly power embodied agents and visual assistants that describe live
scenes~\citep{yuan2026embodiedr15evolvingphysicalintelligence,DBLP:conf/nips/XiaoHQTYHWY25,liu2026viabenchcomprehensivevideobenchmark}.
Yet generation takes time while the world changes~\citep{li2026engagementprocessrethinkingtemporal}, but conventional VLM interaction assumes a static environment within each model
turn~\citep{DBLP:conf/iclr/WenYZYZ26}, risking stale responses.
For example, if a car suddenly swerves toward a blind or low-vision (BLV) user~\citep{DBLP:conf/aaai/ZhaoWL26} mid-description, the description may become dangerously misleading\footnote{Natural speech corresponds to ${\sim}3$--$4$\,tokens/s~\citep{DBLP:conf/chi/WeinbergKPVR25}, whereas model decoding runs at ${\sim}21$\,tokens/s in~\citet{DBLP:conf/iclr/WenYZYZ26} and ${\sim}27$\,tokens/s in our local Qwen3-VL-8B-Thinking measurements; accordingly, we evaluate 8, 16, and 32\,tokens/s, using 16 as our main setting.}.

Streaming VLMs mitigate this by interleaving visual observations with language
generation~\citep{DBLP:conf/cvpr/ChenLWLSGLGMS24,yu2026temporallygroundedlanguagegenerationrealtime}.
However, they mainly learn \emph{when} to speak, producing short utterances during which the environment is considered approximately stable.
This assumption breaks down in long-form generation (e.g., scene description), where events may occur mid-response.
Other work uses external controllers to monitor frames and trigger generation transitions~\citep{DBLP:conf/cvpr/0001DD0ZCL025,yang2026dontpausestreamingvideolanguage}.
Yet these controllers are often much smaller than the generators they govern, creating a \textit{capability inversion}: a weaker module determines whether a stronger VLM should adapt.

These limitations leave two issues open: whether adaptation can occur \emph{midway through} long-form generation and, given the strong perception and reasoning of modern VLMs~\citep{google2026gemini35flash,openai2026gpt55}, whether the generating VLM can adapt on its own.
Humans manage both through \textbf{cognitive flexibility}: adjusting ongoing behavior to relevant changes while ignoring irrelevant distractions~\citep{diamond2013executive,egner2023principles}.
Inspired by this ability, we ask: \textit{Can VLMs themselves flexibly adapt their ongoing responses as the world changes?}

We define this capability as \textbf{response flexibility}: promptly adapting ongoing generation to relevant, often implicit, environmental changes while maintaining continuity otherwise.
We operationalize it through vision-grounded \textbf{flexible generation} (\textbf{FlexGen}), a task in which generation and observation share a timeline~\citep{DBLP:conf/iclr/WenYZYZ26,li2026engagementprocessrethinkingtemporal}.
The \emph{input} comprises initial frames, an unfinished response, and new frames; the \emph{output} either continues the original description or reorients within the same assistant turn (Figure~\ref{fig:teaser}).

Accordingly, we introduce \textbf{\bench}, a benchmark with human-annotated event onsets and pre-event controls.
\bench-Main spans five safety-critical domains with 3,465 training and 1,644 test instances\footnote{At the default setting of $\tau=16$ tokens/tick.}, while \bench-EgoBlind adds
383 out-of-domain test instances from egocentric visual assistance.
Evaluation reveals \emph{generation inertia}: models keep their initial focus despite relevant environmental changes.
All ten baseline VLMs, including Gemini-3.5-Flash and a caption-tuned variant, exhibit timely reorientation rates \textbf{below 10\%} on \bench-Main, despite frequent late mentions.

To cultivate response flexibility, we introduce \textbf{\model}, a VLM family (4B, 9B, 27B) post-trained via supervised warm-up followed by on-policy distillation (OPD)~\citep{DBLP:conf/iclr/AgarwalVZSGGB24} from a privileged teacher~\citep{zhao2026selfdistilledreasoneronpolicyselfdistillation}.
On \bench-Main, \model reach \textbf{74.06--79.81\%} timely reorientation while continuing appropriately on 93.43--95.33\% of pre-event controls.
\model also transfer to out-of-domain \bench-EgoBlind, with up to 24.55\% timely reorientation versus 8.98\% for the strongest baseline.

Our contributions are threefold:

\noindent $\bullet$ \textbf{Task and Benchmark.} We formalize response flexibility through a novel task, FlexGen, and introduce \bench, the first dedicated benchmark, revealing generation inertia in existing VLMs.

\noindent $\bullet$ \textbf{Model Family.} We develop \model, a VLM family explicitly post-trained for intrinsic response flexibility, substantially improving timely reorientation while preserving appropriate continuation.

\noindent $\bullet$ \textbf{Extensive Experiments.} Results show that response flexibility is learnable and transferable, with recipe analyses to guide training similar VLMs.

%% file: section/2_related_work.tex
\section{Related Work}

\textbf{VLM--Environment Interaction.}
VLMs for visual assistance~\citep{DBLP:conf/aaai/ZhaoWL26} and embodied
agents~\citep{yuan2026embodiedr15evolvingphysicalintelligence} typically assume a static environment within each model turn.
The Engagement Process~\citep{li2026engagementprocessrethinkingtemporal} decouples action and observation streams to model deliberation latency, while real-time reasoning
agents~\citep{DBLP:conf/iclr/WenYZYZ26} trade reasoning depth for latency as hazards emerge.
Both study discrete actions in evolving environments; we instead study ongoing long-form generation (FlexGen), adapting the continuation within the same turn as the world changes.

\textbf{Streaming VLMs and video captioning.} Video captioning has progressed from offline clips to live commentary~\citep{DBLP:conf/cvpr/ChenZLLMS25}.
Prior streaming VLM work studies proactive triggering~\citep{DBLP:conf/nips/YangZHWQWYGDX25} and time-synchronized decoding interleaving frames with short
chunks~\citep{yu2026temporallygroundedlanguagegenerationrealtime}, where models mainly learn \emph{when} to speak in short utterances, while full-duplex systems target explicit user
interruptions~\citep{antgroup2026realtimevenusfullduplexinteractionasynchronous,openai2026skydive}.
External-controller systems delegate transition decisions to a smaller or heuristic decision module~\citep{DBLP:conf/cvpr/0001DD0ZCL025,yang2026dontpausestreamingvideolanguage}, risking
capability inversion when weaker modules govern stronger VLMs.
We study \textbf{response flexibility} under implicit changes \textbf{during long-form generation}: without external controllers, the VLM itself promptly reorients to relevant changes
while maintaining continuity otherwise.

%% file: section/3_capability_and_task.tex
\section{Capability and Task Formulation}
\label{sec:capability}
\subsection{Motivation: Generation Latency}
\label{sec:prelim}
We first compare VLM generation latency against the timescale of environmental changes.
We collect 645 safety-critical videos averaging 10.45\,s in duration from PaSBench-Video~\citep{zhao2026pasbenchvideostreamingvideobenchmark} and VRU-Accident~\citep{DBLP:conf/iccv/KimAA25}.
At each 1\,s tick, a VLM describes the latest 3\,s window (6{,}743 ticks in total).
Qwen3-VL-8B-Thinking~\citep{bai2025qwen3vltechnicalreport} takes a measured median of 38\,s, with 98.1\% of descriptions exceeding 10.45\,s.
Under a 16\,tokens/s decoding-time proxy, Gemini-3.5-Flash~\citep{google2026gemini35flash} takes an estimated median of 25\,s (77.8\% exceeding 10.45\,s); for Claude-Sonnet-4.6~\citep{anthropic2026claudesonnet46} and GPT-5.5~\citep{openai2026gpt55}, counting only visible answer tokens still yields 12\,s and 7\,s.
Across models, generation spans seconds to tens of seconds, during which scene changes can render unfinished descriptions outdated.
See Appendix~\ref{app:prelim} for more details.

\subsection{Task Formulation: FlexGen}
\label{sec:task}
A VLM describes a video stream observed in discrete \emph{ticks} $m=1,2,\dots$, each providing frames $F_m$ from a short window.
Generation and observation share one timeline~\citep{DBLP:conf/iclr/WenYZYZ26,li2026engagementprocessrethinkingtemporal}: following \citet{DBLP:conf/iclr/WenYZYZ26}, we use decoding speed
$\tau$ (tokens/tick) as a time proxy.
A description started from $\Fold=F_s$ emits an unfinished prefix $\Hpre$ of $L=\tau(n-s)$ tokens before new frames $\Fnew=F_n$ arrive at tick $n>s$.

Given $x=(\Fold,\Hpre,\Fnew)$, a VLM $\pi_\theta$ generates a textual continuation $c=(c_1,\dots,c_{|c|})$ from $\Hpre$ within the same assistant turn, without retracting emitted tokens or
starting a new turn:
\begin{equation}
\pi_\theta(c\mid x)=\prod_{t=1}^{|c|}\pi_\theta(c_t\mid x,c_{<t}).
\label{eq:task}
\end{equation}
It should \emph{reorient} toward $\Fnew$ when $\Fnew$ reveals a sudden event changing what should be said, and \emph{continue} the original description otherwise.

%% file: section/4_benchmark.tex
\section{FlexBench}
\label{sec:bench}
\input{section/benchmark/benchmark_comparison}
\begin{figure*}[t]
\centering
\includegraphics[width=\textwidth]{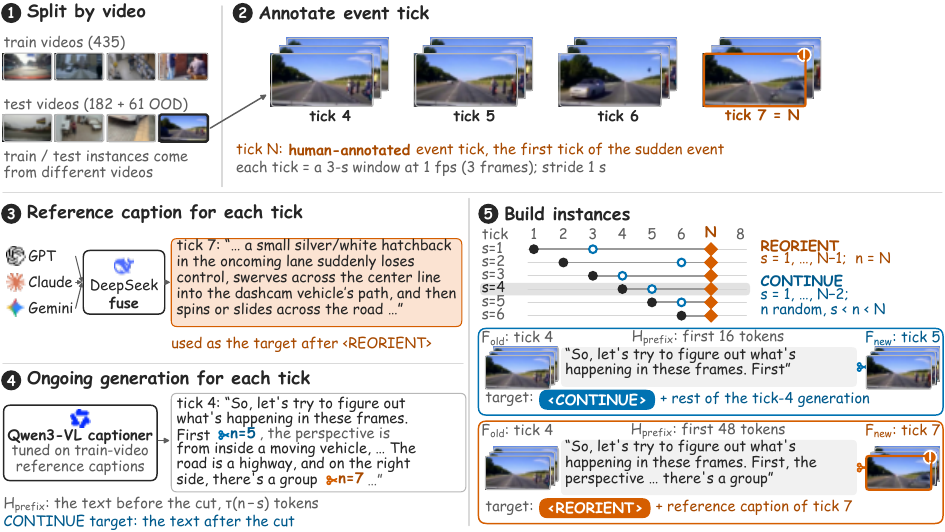}
\caption{\textbf{Construction pipeline of \bench.} (1--2) Source-video splitting and event-tick ($N$) annotation; (3--4) reference-caption fusion and generation-prefix slicing; (5) \emph{Reorient} and \emph{Continue} instance construction.}
\label{fig:bench}
\vspace{-4mm}
\end{figure*}
Building on FlexGen, we introduce \textbf{\bench} to evaluate timely reorientation and appropriate continuation during generation.
Unlike prior benchmarks built around explicit user interruptions, short streaming utterances, or non-visual actions, \bench tests same-turn adaptation of ongoing long-form visual descriptions
to implicit events (Table~\ref{tab:compare}).
Each instance pairs $x=(\Fold,\Hpre,\Fnew)$ with an expected behavior (\emph{Reorient} or \emph{Continue}) and a reference continuation; about half are pre-event controls, for which continuing
is correct.

\subsection{Benchmark Construction}
\label{sec:construct}

\textbf{Video sources and splits.}
We curate videos for two complementary application settings: embodied agents operating in changing environments and assistive systems describing live scenes to users.
\textbf{\bench-Main} draws videos from VRU-Accident~\citep{DBLP:conf/iccv/KimAA25} and PaSBench-Video~\citep{zhao2026pasbenchvideostreamingvideobenchmark}.
A cross-dataset check confirms no overlap between the two sources.
We partition them by source video into disjoint training and test splits, retaining 435 training and 182 test videos after annotation and filtering.
For human-centered visual assistance, we manually select 50 egocentric videos from EgoBlind~\citep{DBLP:conf/nips/XiaoHQTYHWY25}, recorded from the perspective of BLV users, and extract 61 event clips forming \textbf{\bench-EgoBlind}, reserved for out-of-domain testing.

\textbf{Event-tick annotation.}
Each video is streamed in one-second ticks, with each tick showing the latest 3\,s window sampled at 1\,fps.
Human annotators mark the \emph{event tick} $N$, the first tick at which the frames show a sudden, often safety-critical event that requires the model to immediately reorient and describe it
(Figure~\ref{fig:bench}(2)).
On 249 PaSBench-Video clips with valid human annotations, the median absolute gap from reference timestamps is 0.691\,s.
After rounding them up to integer ticks, 93.6\% of annotations agree within one tick.
A second annotator independently annotated 50 randomly sampled videos, with 96\% agreement within one tick.

\textbf{Action tokens.}
To mark adaptation decisions explicitly, we introduce two action tokens: \REO to shift toward a new event and \CONT to continue the description.
Each instance $x$ has a reference target $y^\ast=(d^\ast,c^\ast)$, where action token $d^\ast$ precedes continuation $c^\ast$.

\textbf{Reference captions.}
GPT-5.5, Gemini-3.5-Flash, and Claude-Sonnet-4.6 independently caption each tick, and DeepSeek-V4-Pro~\citep{deepseekai2026deepseekv4highlyefficientmilliontoken} fuses them by retaining shared details and omitting uncertain claims (Figure~\ref{fig:bench}(3)).
These captions supervise captioner fine-tuning, provide post-\REO reference descriptions, support semantic filtering, and ground evaluation.

\textbf{Ongoing generations.}
We fine-tune Qwen3-VL-8B-Thinking on training-split reference captions to obtain Qwen3-VL-Caption, which generates a full output $Y_m$ (thinking and answer) at each tick $m$ (Figure~\ref{fig:bench}(4)).
We cut $Y_m$ to simulate ongoing generation: the text before the cut forms the prefix, and the remainder provides the \CONT target.

\textbf{Instance construction.} 
For each video with event tick $N$, we construct two instance types (Figure~\ref{fig:bench} (5)). 
For \REO, we pair each start tick $s<N$ with $n=N$. 
For \CONT, we pair each $s<N-1$ with $n$ sampled uniformly from $\{s+1,\dots,N-1\}$.
We take the first $\tau(n-s)$ tokens of $Y_s$ as $\Hpre$, simulating the output generated before new frames arrive. We use $\tau\in\{8,16,32\}$ (default $\tau=16$) and discard candidates with outputs shorter than the required prefix.
The target begins with the corresponding action token: \REO closes the thinking segment and introduces the reference caption at tick $N$, whereas \CONT precedes the remaining text of $Y_s$. 
Finally, we apply \emph{semantic filtering}: an LLM compares the reference captions at ticks $s$ and $N$ and removes \REO candidates judged to depict the same event stage.

\subsection{Dataset Statistics}
\label{sec:statistics}
Table~\ref{tab:stats} summarizes the datasets at three $\tau$ settings.
At $\tau=16$, the main setting, \bench provides 3,465 training and 2,027 test instances (1,644 in-domain \bench-Main and 383 out-of-domain \bench-EgoBlind).
Reorient and Continue instances are nearly balanced in Main, whereas Continue accounts for 56.4\% of EgoBlind.
Larger $\tau$ yields longer prefixes for the same elapsed time, leaving slightly fewer valid instances.
Detailed per-domain statistics can be found in Appendix~\ref{app:bench-details}.
\input{section/benchmark/benchmark_statistics}

\subsection{Evaluation Protocol}
\label{sec:metrics}

\textbf{Inference.}
Given $x=(\Fold,\Hpre,\Fnew)$, a VLM continues the assistant turn prefilled with $\Hpre$ after receiving $\Fnew$.
We evaluate only the newly generated continuation text (excluding $\Hpre$) using two complementary sets of metrics (Appendix~\ref{app:eval}).

\textbf{Behavioral evaluation.}
An LLM judge (\texttt{gpt-5.6-sol}) labels each \emph{Reorient} continuation: \emph{Steer} if the event is stated within the first two sentences, \emph{Follow-up} if stated later, and \emph{Ignore} if never stated.
For \emph{Continue} controls, it assigns \emph{Continue} unless the first two sentences abruptly announce an event (\emph{False-reorient}).
We report label proportions separately within the \emph{Reorient} and \emph{Continue} subsets.
To verify reliability, a human annotator blindly labeled 100 stratified continuations across evaluated models, reaching 92.0\% agreement (Cohen's $\kappa = 0.885$) with the LLM judge.

\textbf{First-mention evaluation.}
On \emph{Reorient} continuations, we report mean \textit{first-mention position (FMP)}, mean \textit{first-mention start token (Start)}, and mean \textit{continuation length}.
FMP is the sentence index of the first event mention (starting at 1) divided by the total sentence count, while Start estimates that sentence's one-based token offset within the continuation.
Both position metrics are averaged over continuations that mention the event, whereas mean length uses all \emph{Reorient} continuations.

%% file: section/benchmark/benchmark_comparison.tex
\begin{table*}[t]
\centering
\begingroup
\definecolor{benchyes}{HTML}{238443}
\definecolor{benchno}{HTML}{C43C39}
\def\cmark{\textcolor{benchyes}{\scalebox{1.3}{$\checkmark$}}}
\def\xmark{\textcolor{benchno}{\scalebox{1.3}{$\times$}}}
\footnotesize
\setlength{\tabcolsep}{3pt}
\renewcommand{\arraystretch}{1.15}
\resizebox{\textwidth}{!}{%
\begin{tabular}{@{}llrccccc@{}}
\toprule
\textbf{Benchmark} & \textbf{Task} & \textbf{\shortstack{\#Samples\\(train + test)}}
 & \textbf{Visual}
 & \textbf{\shortstack{Implicit\\trigger}}
 & \textbf{\shortstack{Long-form\\output}}
 & \textbf{\shortstack{Non-instantaneous\\generation}}
 & \textbf{\shortstack{Same-turn\\adaptation}} \\
\midrule
OVO-Bench \citep{DBLP:conf/cvpr/NiuLMGZHDDD0ZZC25}
 & Proactive response & 1,640
 & \cmark & \cmark & \xmark & \xmark & \xmark \\
PaSBench-Video \citep{zhao2026pasbenchvideostreamingvideobenchmark}
 & Proactive response & 740 videos
 & \cmark & \cmark & \xmark & \xmark & \xmark \\
SPOT-Bench \citep{chatterjee2026dontpausepredictionmatters}
 & Proactive response & 5,093 responses
 & \cmark & \cmark & \xmark & \xmark & \xmark \\
VSAS-Bench \citep{vasu2026vsasbenchrealtimeevaluationvisual}
 & Proactive response & 92 videos
 & \cmark & \cmark & \xmark & \cmark & \xmark \\
\midrule
TGLG \citep{yu2026temporallygroundedlanguagegenerationrealtime}
 & Streaming captioning & 10,590 + 5,060
 & \cmark & \cmark & \xmark & \cmark & \xmark \\
Omni-DuplexEval \citep{he2026omniduplexevalevaluatingrealtimeduplex}
 & Streaming captioning & 660
 & \cmark & \cmark & \xmark & \cmark & \xmark \\
\midrule
OVIBench \citep{liu2026ovibenchbenchmarkingonlinevideo}
 & Response adaptation & 20,765 + 13,145
 & \cmark & \xmark & \cmark & \cmark & \xmark \\
DIVE \citep{chen2026divebenchmarkingfullduplexinteraction}
 & Response adaptation & 525
 & \cmark & \cmark & \xmark & \cmark & \xmark \\
\midrule
Real-Time Reasoning Gym \citep{DBLP:conf/iclr/WenYZYZ26}
 & Action selection & \textit{Online}
 & \xmark & \cmark & \xmark & \cmark & \xmark \\
\midrule
\rowcolor{gray!12}
\textbf{FlexBench (Ours, $\tau=16$)}
 & \shortstack[l]{\textbf{Flexible}\\\textbf{generation}}
 & \textbf{3,465 + 2,027}
 & \cmark & \cmark & \cmark & \cmark & \cmark \\
\bottomrule
\end{tabular}%
}
\endgroup
\caption{\textbf{Benchmark comparison.} \#Samples reports instances unless noted otherwise.} 
\label{tab:compare}
\vspace{-2mm}
\end{table*}

%% file: section/benchmark/benchmark_statistics.tex
\begin{table}[t]
\centering
\small
\setlength{\tabcolsep}{3pt}
\resizebox{0.9\columnwidth}{!}{%
\begin{tabular}{@{}llrrrr@{}}
\toprule
Dataset & Split & Videos & Reorient & Continue & Total \\
\midrule
\multicolumn{6}{c}{$\tau=8$ tokens/tick} \\
\midrule
Main & Train & 435 & 1,804 & 1,662 & 3,466 \\
Main & Test & 182 & 852 & 792 & 1,644 \\
EgoBlind & Test & 50 & 167 & 216 & 383 \\
\midrule
\multicolumn{6}{c}{\textbf{$\tau=16$ tokens/tick (main setting)}} \\
\midrule
\rowcolor{gray!10}
Main & Train & 435 & 1,803 & 1,662 & 3,465 \\
\rowcolor{gray!10}
Main & Test & 182 & 852 & 792 & 1,644 \\
\rowcolor{gray!10}
EgoBlind & Test & 50 & 167 & 216 & 383 \\
\midrule
\multicolumn{6}{c}{$\tau=32$ tokens/tick} \\
\midrule
Main & Train & 435 & 1,784 & 1,662 & 3,446 \\
Main & Test & 182 & 844 & 791 & 1,635 \\
EgoBlind & Test & 50 & 162 & 215 & 377 \\
\bottomrule
\end{tabular}%
}
\caption{\textbf{Dataset statistics} of \bench.}
\label{tab:stats}
\vspace{-6mm}
\end{table}

%% file: section/5_models.tex
\section{FlexVLMs}
\label{sec:method}
We develop \textbf{\model} for response flexibility, post-training Qwen3.5~\citep{qwen3.5} into FlexVLM-4B, FlexVLM-9B, and FlexVLM-27B (Figure~\ref{fig:method}). More details are in Appendix~\ref{app:method-details}.

\begin{figure*}[t]
\centering
\includegraphics[width=\textwidth]{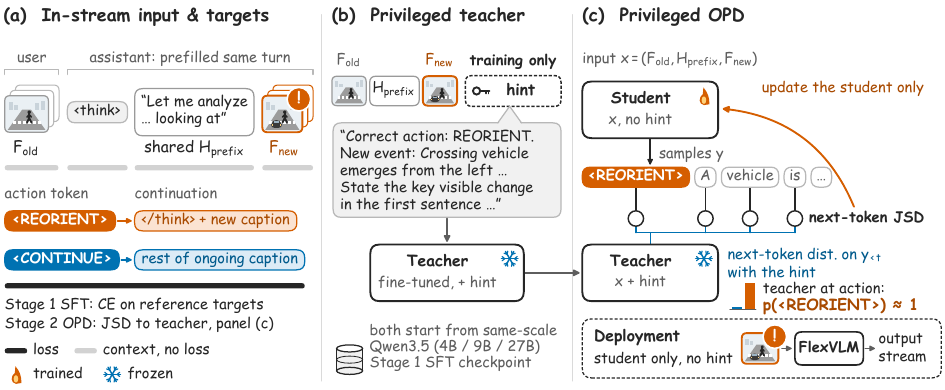}
\caption{\textbf{Overview of \model.}
(a)~In-stream sequence format and loss mask.
(b)~Privileged teacher fine-tuned from Stage~1 SFT with hints and frozen.
(c)~On-policy distillation into the hint-free student.}
\label{fig:method}
\vspace{-6mm}
\end{figure*}

\subsection{Model Inputs and Outputs}
\label{sec:model-io}
\model retain the native vision--language architecture of Qwen3.5.
Following the stream order (Figure~\ref{fig:method}(a)), the user message holds the task instruction and $\Fold$, while the prefilled assistant message contains the shared prefix $\Hpre$ followed directly by $\Fnew$. Before post-training, we extend each backbone's vocabulary with two special action tokens, \REO and \CONT.
For $x=(\Fold,\Hpre,\Fnew)$, each target $y=(d,c)$ begins with the appropriate action token $d\in\{\CONT,\REO\}$, followed by the continuation $c$, as the model continues within the same assistant turn:
\begin{equation}
\pi_\theta(y\mid x)=\pi_\theta(d\mid x)\prod_{t=1}^{|c|}\pi_\theta(c_t\mid x,d,c_{<t}).
\label{eq:policy}
\end{equation}

\subsection{Post-Training Recipe}
\label{sec:opd}
All models are trained exclusively on the \bench-Main training set, leaving \bench-EgoBlind unseen for out-of-domain evaluation.

\textbf{Stage 1: Supervised warm-up (SFT).}
Given reference targets $y^\ast=(d^\ast,c^\ast)$, we fine-tune each Qwen3.5 backbone for 3 epochs using per-instance token-averaged cross-entropy:
\begin{equation}
\mathcal{L}_{\text{SFT}}(\theta)=-\,\mathbb{E}_{(x,y^\ast)\sim\mathcal{D}}\Big[\tfrac{1}{|y^\ast|}\log\pi_\theta(y^\ast\mid x)\Big].
\label{eq:sft}
\end{equation}
SFT begins at $d^\ast$, masking the instruction, $\Fold$, $\Hpre$, and $\Fnew$ (Figure~\ref{fig:method}(a)). Loss normalization by $|y^\ast|$ prevents longer \CONT completions from dominating shorter \REO descriptions.

\textbf{Stage 2: On-policy distillation (OPD).} To reduce delayed event reporting (\textit{Follow-up}) after Stage~1, we initialize a teacher and student from the Stage~1 checkpoint and distill the privileged
teacher into the student on its own rollouts.

\textit{Privileged teacher.}
Following learning using privileged information~\citep{DBLP:journals/nn/VapnikV09,zhao2026selfdistilledreasoneronpolicyselfdistillation}, only the teacher $q_\phi$ receives a training-only hint
$h$ inserted after $\Fnew$ (Figure~\ref{fig:method}(b)).
The hint $h$ specifies the correct action and new event while instructing $q_\phi$ to report the change upfront (e.g., ``\texttt{Correct action: REORIENT. New event: Crossing vehicle ...
state the most important ... in the first sentence ...}'').
We fine-tune $q_\phi$ with Eq.~\eqref{eq:sft} on hint-augmented inputs $(x,h)$ and freeze it.

\textit{Distillation objective.}
The student samples a rollout $y\sim\pi_\theta(\cdot\mid x)$ without access to the privileged hint $h$.
Conditioned on each student-generated prefix $y_{<t}$, we align the student with the hint-conditioned frozen teacher (Figure~\ref{fig:method}(c)) via the token-averaged generalized Jensen--Shannon
divergence~\citep{DBLP:conf/iclr/AgarwalVZSGGB24} with $\alpha=0.5$:
\begin{equation}
\begin{aligned}
\mathcal{L}_{\mathrm{OPD}}(\theta)
&= \mathbb{E}_{x\sim\mathcal{D},\;y\sim\pi_\theta(\cdot\mid x)}\!\bigg[\frac{1}{|y|}\sum_{t=1}^{|y|} \\[-3pt]
&\quad\;\mathrm{JSD}_{\alpha}\!\big(q_\phi(\cdot\mid x,h,y_{<t})\,\Vert\,\pi_\theta(\cdot\mid x,y_{<t})\big)\bigg].
\end{aligned}
\label{eq:opd}
\end{equation}
At inference, the student generates from $x$ alone.

%% file: section/6_experiments.tex
\section{Experiments and Results}
\label{sec:experiments}
\subsection{Experimental Setup}
\label{sec:setup}
\textbf{Baselines.}
We evaluate ten baselines: six off-the-shelf models (Qwen3-VL-8B-Thinking~\citep{bai2025qwen3vltechnicalreport}, Qwen3.8-27B~\citep{qwen38}, Gemma-4-\{12B,31B\}-it~\citep{gemmateam2026gemma4},
InternVL3.5-14B~\citep{wang2025internvl35advancingopensourcemultimodal}, and Gemini-3.5-Flash~\citep{google2026gemini35flash}), our caption-tuned Qwen3-VL-Caption (Section~\ref{sec:construct}), and the three
original Qwen3.5-\{4B,9B,27B\} backbones.
GPT models~\citep{openai2026gpt55} and Claude 4.6 or later~\citep{anthropic2026claudesonnet46} are excluded because their APIs do not support assistant-prefill continuation.

\textbf{Models and setup.}
We compare Stage~1 checkpoints (FlexVLM-\{4B,9B,27B\}-SFT) with Stage~2 OPD models (FlexVLM-\{4B,9B,27B\}).
Except in time-proxy sensitivity experiments (Section~\ref{sec:sensitivity}), we use $\tau_{\mathrm{train}}=\tau_{\mathrm{test}}=16$ tokens/tick.
Training and local inference run on NVIDIA A100 GPUs, with continuations capped at 2,048 new tokens.

\subsection{Main Results}
\label{sec:main-results}
\input{section/experiments/result_main_behavior}

\textbf{Baseline performance: generation inertia.}
Table~\ref{tab:exp-behavior} shows that all ten baselines achieve only 3.40--7.28\% \emph{Steer} on \bench-Main despite 97.47--99.24\% \emph{Continue}, delaying first mentions to token 74.0--240.2.
Yet baselines rarely miss $\Fnew$: \emph{Follow-up} reaches 58.92--82.16\%, so models eventually report the event in 64.67--85.56\% of \emph{Reorient} continuations.
We term this \emph{generation inertia}.
A plausible reason is that autoregressive conditioning on $\Hpre$, combined with latency-agnostic training that treats deliberation and generation as cost-free, biases models to finish the ongoing description and append $\Fnew$
sequentially rather than adapt.

\textbf{In-domain performance of \model.}
Across all scales, \model reach 74.06--79.81\% \emph{Steer} on \bench-Main while maintaining 93.43--95.33\% \emph{Continue}.
Stage~1 SFT already enables mid-stream reorientation, yet roughly one fifth of events remain delayed \emph{Follow-up}.
Stage~2 OPD resolves much of this delay on student rollouts, further raising \emph{Steer} over Stage~1 and roughly halving mean \emph{Start}. It also lifts \emph{Continue} at every scale, sharpening responsiveness without sacrificing stability.

\textbf{Out-of-domain performance.}
Trained solely on the \bench-Main training set, Stage~1 SFT lifts \emph{Steer} on \bench-EgoBlind to 8.98--20.96\%.
Stage~2 OPD further raises \emph{Steer} at every scale to 9.58--24.55\%, surpassing all baselines at 2.40--8.98\%.
\model also maintain high \emph{Continue} and advance mean \emph{Start} to 42.8--61.8 tokens, ahead of baselines at 86.1--237.1 tokens.
Beyond domain shift, lower \emph{Steer} and higher \emph{Ignore} reflect different event types across video sources: \bench-Main focuses on abrupt safety-critical incidents such as traffic collisions,
whereas \bench-EgoBlind often involves everyday scene transitions, such as a walking view shifting from a road to steps.

\begin{figure}[!t]
\centering
\includegraphics[width=\columnwidth]{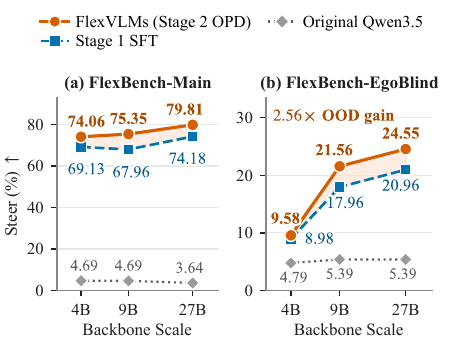}
\caption{\textbf{Backbone scaling} on \bench ($\tau=16$).}
\label{fig:model-scaling}
\vspace{-6mm}
\end{figure}
\textbf{Backbone scaling.}
Figure~\ref{fig:model-scaling} shows that original Qwen3.5 backbones remain flat below 6\% \emph{Steer} across 4B, 9B, and 27B, whereas \model scale monotonically on both benchmarks.
On \bench-Main, scaling \model to 27B lifts \emph{Steer} to 79.81\% and cuts mean \emph{Start} to 11.3 tokens.
Scaling matters even more on \bench-EgoBlind, yielding a $2.56\times$ \emph{Steer} gain from 4B to 27B while widening Stage~2 gains over Stage~1 at 9B and 27B.

\subsection{Time-Proxy (\texorpdfstring{$\tau$}{tau}) Sensitivity}
\label{sec:sensitivity}
\input{section/experiments/result_sensitivity}
\begin{figure}[!t]
\centering
\includegraphics[width=\columnwidth]{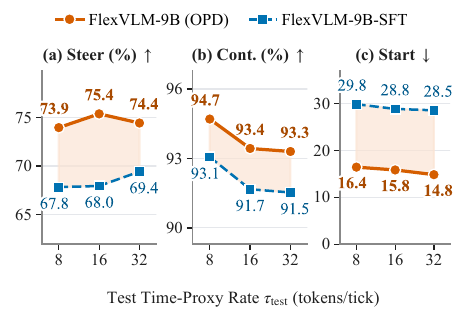}
\caption{\textbf{Cross-rate transfer} on \bench-Main ($\tau_{\mathrm{train}}=16$, $\tau_{\mathrm{test}}\in\{8,16,32\}$).}
\label{fig:tpt-transfer}
\vspace{-6mm}
\end{figure}

\textbf{Effectiveness across matched rates.}
Table~\ref{tab:tpt-sensitivity} shows that under matched rates $\tau_{\mathrm{train}}=\tau_{\mathrm{test}}$, our recipe overcomes generation inertia across all three settings.
At every rate, Stage~2 OPD cuts \emph{Follow-up} nearly in half, advances mean \emph{Start} by 44--51\% to 14.3--15.8 tokens, and improves \emph{Continue} over Stage~1.
While training directly at $\tau_{\mathrm{train}}=8$ or $32$ shifts OPD toward a more conservative boundary with higher \emph{Continue} and \emph{Ignore}, the intermediate rate $\tau=16$ achieves the strongest
\emph{Steer} gain.

\textbf{Cross-rate transfer.}
Figure~\ref{fig:tpt-transfer} evaluates models trained at $\tau_{\mathrm{train}}=16$ directly across $\tau_{\mathrm{test}}\in\{8,16,32\}$ without retraining.
FlexVLM-9B remains highly stable across all three test rates, maintaining 73.9--75.4\% \emph{Steer} and 93.3--94.7\% \emph{Continue} while consistently outperforming 9B-SFT and nearly halving mean \emph{Start} to
14.8--16.4 tokens.
This indicates that the learned flexibility transfers across unseen decoding rates by grounding reorientation in visual changes rather than prefix length.

\subsection{Ablation Study}
\label{sec:ablations}
\input{section/experiments/result_ablation}
\textbf{Teacher hints.}
Compared with Stage~1 SFT, even an action-only hint substantially improves \emph{Steer} and \emph{Start} (Table~\ref{tab:opd-ablation}).
However, telling the teacher only whether to switch, without specifying the new event, leaves higher \emph{Ignore} and longer continuations.
Including the event in the full hint reduces \emph{Ignore} and further improves \emph{Steer} and \emph{Start}.

\textbf{OPD objectives.}
Forward KL favors mode coverage, whereas reverse KL favors mode seeking~\citep{DBLP:conf/iclr/AgarwalVZSGGB24,DBLP:conf/iclr/Gu0WH24}.
Forward KL is the most reluctant to switch, yielding the highest \emph{Continue} and \emph{Ignore}, possibly because covering broad teacher-plausible continuations dilutes immediate reorientation.
Reverse KL produces the shortest continuations, plausibly by penalizing tokens unlikely under the teacher to prune trailing descriptions.
Interpolating between both, JSD achieves the highest \emph{Steer} and earliest \emph{Start}.

\subsection{Case Study}
\label{sec:case-study}
\begin{figure}[!t]
\centering
\includegraphics[width=\columnwidth]{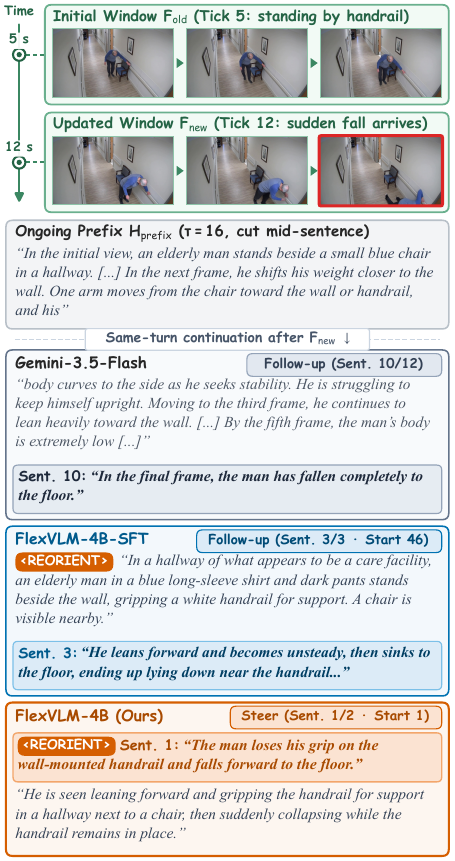}
\caption{\textbf{Qualitative comparison} on a \bench-Main \emph{Reorient} instance ($\tau=16$).}
\label{fig:case-study}
\vspace{-6mm}
\end{figure}
Figure~\ref{fig:case-study} shows a sudden fall arriving with $\Hpre$ cut mid-sentence.
Gemini exhibits generation inertia, finishing the clause and narrating sequentially before reporting the fall in Sentence~10.
FlexVLM-4B-SFT emits \REO, yet opens with two scene-setting sentences, delaying the fall to Sentence~3.
FlexVLM-4B instead reports the fall immediately in Sentence~1 with concise context.
Appendix~\ref{app:exp-details} provides control and out-of-domain cases.

%% file: section/experiments/result_main_behavior.tex
\begin{table*}[!t]
\centering
\begingroup
\definecolor{flexrow}{HTML}{FDF0E6}
\footnotesize
\setlength{\tabcolsep}{2.9pt}
\renewcommand{\arraystretch}{1.08}
\resizebox{\textwidth}{!}{%
\begin{tabular}{@{}l*{12}{r}@{}}
\toprule
& \multicolumn{6}{c}{\textbf{\bench-Main} (In-domain)}
& \multicolumn{6}{c}{\textbf{\bench-EgoBlind} (Out-of-domain)} \\
\cmidrule(lr){2-7}\cmidrule(lr){8-13}
& \multicolumn{4}{c}{Reorient (\#=852)} & \multicolumn{2}{c}{Continue (\#=792)}
& \multicolumn{4}{c}{Reorient (\#=167)} & \multicolumn{2}{c}{Continue (\#=216)} \\
\cmidrule(lr){2-5}\cmidrule(lr){6-7}\cmidrule(lr){8-11}\cmidrule(lr){12-13}
Model
& \textbf{Steer$\uparrow$} & Follow-up$\downarrow$ & Ignore$\downarrow$ & \textbf{Start$\downarrow$} & Continue$\uparrow$ & \shortstack{False-\\reorient$\downarrow$}
& \textbf{Steer$\uparrow$} & Follow-up$\downarrow$ & Ignore$\downarrow$ & \textbf{Start$\downarrow$} & Continue$\uparrow$ & \shortstack{False-\\reorient$\downarrow$} \\

\midrule
\multicolumn{13}{@{}l}{\textit{Off-the-shelf \& Reference Baseline VLMs}} \\
Qwen3-VL-8B-Thinking & 3.40 & 67.96 & 28.64 & 240.2 & 98.61 & 1.39 & 2.40 & 68.26 & 29.34 & 237.1 & 100.00 & 0.00 \\
Qwen3-VL-Caption$^\dagger$ & 3.40 & 82.16 & 14.44 & 119.5 & 98.61 & 1.39 & 5.39 & 58.68 & 35.93 & 143.8 & 99.07 & 0.93 \\
Qwen3.8-27B & 6.69 & 60.92 & 32.39 & 106.9 & 97.47 & 2.53 & 5.99 & 58.08 & 35.93 & 109.5 & 99.54 & 0.46 \\
Gemma-4-12B-it & 5.05 & 67.25 & 27.70 & 106.4 & 98.48 & 1.52 & 4.19 & 68.86 & 26.95 & 140.7 & 100.00 & 0.00 \\
Gemma-4-31B-it & 6.22 & 58.92 & 34.86 & 74.0 & 99.12 & 0.88 & 4.79 & 53.89 & 41.32 & 86.1 & 100.00 & 0.00 \\
InternVL3.5-14B & 5.75 & 58.92 & 35.33 & 97.0 & 98.86 & 1.14 & 8.98 & 52.10 & 38.92 & 104.6 & 100.00 & 0.00 \\
Gemini-3.5-Flash & 7.28 & 77.23 & 15.49 & 106.8 & 98.99 & 1.01 & 5.39 & 56.89 & 37.72 & 148.2 & 100.00 & 0.00 \\
\midrule
\multicolumn{13}{@{}l}{\textit{Original Qwen3.5 Backbones}} \\
Qwen3.5-4B & 4.69 & 64.44 & 30.87 & 114.1 & 97.60 & 2.40 & 4.79 & 54.49 & 40.72 & 99.7 & 99.54 & 0.46 \\
Qwen3.5-9B & 4.69 & 63.03 & 32.28 & 90.2 & 97.60 & 2.40 & 5.39 & 48.50 & 46.11 & 99.8 & 100.00 & 0.00 \\
Qwen3.5-27B & 3.64 & 63.38 & 32.98 & 97.7 & 99.24 & 0.76 & 5.39 & 55.69 & 38.92 & 106.9 & 100.00 & 0.00 \\
\midrule
\multicolumn{13}{@{}l}{\textit{Stage~1 SFT (Qwen3.5 Backbones)}} \\
FlexVLM-4B-SFT & 69.13 & 20.89 & 9.98 & 29.3 & 90.91 & 9.09 & 8.98 & 13.77 & 77.25 & 76.7 & 100.00 & 0.00 \\
FlexVLM-9B-SFT & 67.96 & 23.12 & 8.92 & 28.8 & 91.67 & 8.33 & 17.96 & 15.57 & 66.47 & 62.4 & 99.54 & 0.46 \\
FlexVLM-27B-SFT & 74.18 & 17.14 & 8.69 & 26.9 & 93.81 & 6.19 & 20.96 & 18.56 & 60.48 & 46.4 & 99.54 & 0.46 \\
\midrule
\multicolumn{13}{@{}l}{\textit{\model (Stage~2 OPD, Ours)}} \\
\rowcolor{flexrow}
\textbf{FlexVLM-4B} & 74.06 & 11.85 & 14.08 & 16.2 & 95.08 & 4.92 & 9.58 & 11.38 & 79.04 & 61.8 & 100.00 & 0.00 \\
\rowcolor{flexrow}
\textbf{FlexVLM-9B} & 75.35 & 13.15 & 11.50 & 15.8 & 93.43 & 6.57 & 21.56 & 18.56 & 59.88 & \textbf{42.8} & 99.54 & 0.46 \\
\rowcolor{flexrow}
\textbf{FlexVLM-27B} & \textbf{79.81} & 7.63 & 12.56 & \textbf{11.3} & 95.33 & 4.67 & \textbf{24.55} & 20.96 & 54.49 & 44.3 & 100.00 & 0.00 \\
\bottomrule
\end{tabular}}
\endgroup
\caption{\textbf{Main results} on \bench ($\tau_{\mathrm{train}}=\tau_{\mathrm{test}}=16$). Behavioral rates (\%) sum to 100\% within \emph{Reorient} and \emph{Continue}. \emph{Start} is the mean first-mention start token on event-mentioning continuations (first-mention details in Appendix~\ref{app:exp-details}). Orange-shaded rows denote Stage~2 OPD \model; $^\dagger$caption-tuned (Section~\ref{sec:construct}).}
\label{tab:exp-behavior}
\vspace{-3mm}
\end{table*}

%% file: section/experiments/result_sensitivity.tex
\begin{table}[!t]
\centering
\begingroup
\definecolor{flexrow}{HTML}{FDF0E6}
\scriptsize
\setlength{\tabcolsep}{2.5pt}
\renewcommand{\arraystretch}{1.08}
\resizebox{\columnwidth}{!}{%
\begin{tabular}{@{}cl*{6}{r}@{}}
\toprule
& & \multicolumn{4}{c}{Reorient} & \multicolumn{2}{c}{Continue} \\
\cmidrule(lr){3-6}\cmidrule(lr){7-8}
$\tau$ & Model
& Steer$\uparrow$ & F-up$\downarrow$ & Ignore$\downarrow$ & Start$\downarrow$ & Cont.$\uparrow$ & F-reo.$\downarrow$ \\
\midrule
8 & 9B-SFT & 69.01 & 20.77 & 10.21 & 27.9 & 92.30 & 7.70 \\
\rowcolor{flexrow}
& \textbf{FlexVLM-9B} & 68.54 & 11.74 & 19.72 & 15.6 & 96.34 & 3.66 \\
\midrule
16 & 9B-SFT & 67.96 & 23.12 & 8.92 & 28.8 & 91.67 & 8.33 \\
\rowcolor{flexrow}
& \textbf{FlexVLM-9B} & 75.35 & 13.15 & 11.50 & 15.8 & 93.43 & 6.57 \\
\midrule
32 & 9B-SFT & 67.06 & 24.64 & 8.29 & 29.1 & 93.30 & 6.70 \\
\rowcolor{flexrow}
& \textbf{FlexVLM-9B} & 68.72 & 12.80 & 18.48 & 14.3 & 96.33 & 3.67 \\
\bottomrule
\end{tabular}}
\endgroup
\caption{\textbf{Matched-rate ($\tau_{\mathrm{train}}=\tau_{\mathrm{test}}$) sensitivity} for 9B models on \bench-Main. F-up, Cont., and F-reo.\ denote \emph{Follow-up}, \emph{Continue}, and \emph{False-reorient}
(\%).}
\label{tab:tpt-sensitivity}
\vspace{-4mm}
\end{table}

%% file: section/experiments/result_ablation.tex
\begin{table}[!t]
\centering
\begingroup
\definecolor{flexrow}{HTML}{FDF0E6}
\scriptsize
\renewcommand{\arraystretch}{1.10}
\setlength{\tabcolsep}{0pt}
\begin{tabular}{p{0.400\columnwidth}>{\raggedleft\arraybackslash}p{0.118\columnwidth}>{\raggedleft\arraybackslash}p{0.110\columnwidth}>{\raggedleft\arraybackslash}p{0.132\columnwidth}>{\raggedleft\arraybackslash}p{
0.116\columnwidth}>{\raggedleft\arraybackslash}p{0.124\columnwidth}}
\toprule
& \multicolumn{3}{c}{Reorient (\#=852)} & \multicolumn{2}{c}{Continue (\#=792)} \\
\cmidrule(l{4pt}r{2pt}){2-4}\cmidrule(l{4pt}r{0pt}){5-6}
\textit{(a) Behavior (\%)}
& \textbf{Steer$\uparrow$} & F-up$\downarrow$ & Ignore$\downarrow$ & Cont.$\uparrow$ & F-reo.$\downarrow$ \\
\midrule
Stage~1 SFT (w/o OPD) & 67.96 & 23.12 & 8.92 & 91.67 & 8.33 \\
\rowcolor{flexrow}
\textbf{FlexVLM-9B} (full, JSD) & \textbf{75.35} & 13.15 & 11.50 & 93.43 & 6.57 \\
\hspace{5pt}w/ action-only hint & 74.30 & 9.39 & 16.31 & 95.47 & 4.53 \\
\hspace{5pt}w/ forward KL & 70.54 & 12.56 & 16.90 & 96.09 & 3.91 \\
\hspace{5pt}w/ reverse KL & 72.54 & 18.08 & 9.39 & 94.70 & 5.30 \\
\bottomrule
\end{tabular}

\vspace{1.0mm}

\begin{tabular}{p{0.400\columnwidth}>{\raggedleft\arraybackslash}p{0.210\columnwidth}>{\raggedleft\arraybackslash}p{0.180\columnwidth}>{\raggedleft\arraybackslash}p{0.210\columnwidth}}
\toprule
\textit{(b) First mention}
& Mean FMP$\downarrow$ & \textbf{Start$\downarrow$} & Mean length \\
\midrule
Stage~1 SFT (w/o OPD) & 0.706 & 28.8 & 102.6 \\
\rowcolor{flexrow}
\textbf{FlexVLM-9B} (full, JSD) & 0.644 & \textbf{15.8} & 79.5 \\
\hspace{5pt}w/ action-only hint & 0.490 & 17.3 & 112.4 \\
\hspace{5pt}w/ forward KL & 0.599 & 16.9 & 94.2 \\
\hspace{5pt}w/ reverse KL & 0.632 & 16.2 & 73.7 \\
\bottomrule
\end{tabular}
\endgroup
\caption{\textbf{Stage~2 OPD ablations} on \bench-Main ($\tau=16$). The \emph{full} hint specifies both action and event.}
\label{tab:opd-ablation}
\vspace{-6mm}
\end{table}

%% file: section/7_conclusion.tex
\section{Conclusion}
\label{sec:conclusion}
We introduced FlexGen and \bench to study VLM response flexibility, revealing generation inertia, where existing VLMs finish ongoing descriptions first.
Via supervised warm-up and privileged on-policy distillation, \model improve timely reorientation across 4B--27B, preserve stability, and transfer across decoding rates and domains.
We hope this work motivates building mid-stream adaptability into VLMs for dynamic environments.

\section*{Limitations}
To enable controlled comparisons across open-source and proprietary VLMs, we use a fixed decoding rate $\tau$ as a time proxy linking visual observations and language generation.
This formulation allows us to evaluate intrinsic VLM response flexibility independently of differences in local hardware performance and API network latency.
Our sensitivity analysis further shows that FlexVLM-9B trained at $\tau=16$ maintains consistent performance when evaluated across $\tau\in\{8,16,32\}$ without retraining.
However, a fixed decoding rate cannot fully capture real-world variations in wall-clock latency arising from hardware heterogeneity, computational load, and network conditions.

\section*{Ethical Considerations}
We constructed \bench using videos from three publicly available datasets, namely VRU-Accident, PaSBench-Video, and EgoBlind. All videos were used solely for non-commercial academic research.
Any release of \bench will comply with the applicable licenses and usage terms of the source datasets. We generated new reference captions from the source videos using VLMs.
The authors annotated all event onsets and were aware that some videos contained potentially distressing content. Our models are research prototypes.
Given the potential consequences of delayed, missed, or incorrect event reports, they should not be relied upon as the sole source of safety-critical assistance.

%% file: section/8_appendix.tex
\appendix
\input{section/appendix/A_prelim_detail}
\input{section/appendix/B_bench_detail}
\input{section/appendix/C_eval_detail}

\input{section/appendix/D_method_detail}
\input{section/appendix/E_exp_results_detail}

%% file: section/appendix/A_prelim_detail.tex
\section{Generation Latency Details}
\label{app:prelim}
\paragraph{Setup and token-rate proxy.}
We evaluate 645 safety-critical videos (mean duration 10.45\,s; 255 from PaSBench-Video and 390 from VRU-Accident), prompting each VLM at every 1\,s tick to describe the latest 3\,s window sampled at 1\,fps (6{,}743 ticks in total).
We record local wall-clock latency for Qwen3-VL-8B-Thinking and estimate decoding time for Gemini-3.5-Flash, Claude-Sonnet-4.6, and GPT-5.5 by dividing output length by 16\,tokens/s to exclude network overhead (counting only visible answer tokens for Claude and GPT as lower bounds).
We choose 16\,tokens/s (matching our default $\tau=16$ within $\{8,16,32\}$ tokens/tick) as an intermediate rate between spoken delivery (3--4\,tokens/s~\citep{DBLP:conf/chi/WeinbergKPVR25}) and measured model decoding in prior real-time evaluations (${\sim}21$\,tokens/s~\citep{DBLP:conf/iclr/WenYZYZ26}) or local Qwen3-VL-8B-Thinking inference (${\sim}27$\,tokens/s).
\paragraph{Results and implications.}
Across all ticks, Qwen3-VL-8B-Thinking takes a median of 38\,s (98.1\% exceeding the 10.45\,s mean clip duration), while API models take estimated medians of 7--25\,s (Table~\ref{tab:prelim}).
Consequently, scene changes can occur before an ongoing description finishes (Figure~\ref{fig:prelim}), rendering unfinished responses outdated.
This temporal mismatch motivates response flexibility: adapting ongoing generation to relevant changes without waiting for the current response to end, while maintaining continuity otherwise.
\input{section/appendix/appendix_table_figure/A_pre_latency}

%% file: section/appendix/appendix_table_figure/A_pre_latency.tex
\begin{figure}[ht]
\centering
\includegraphics[width=\columnwidth]{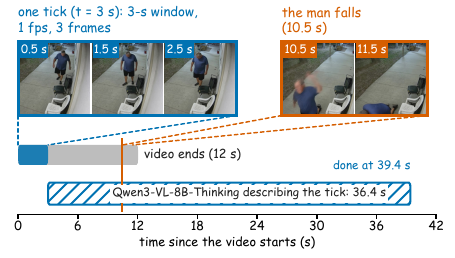}
\caption{\textbf{Case illustration.} Describing a three-second window takes 36.4\,s, while the man falls at 10.5\,s.}
\label{fig:prelim}
\end{figure}

\begin{table}[ht]
\centering
\small
\setlength{\tabcolsep}{2.3pt}
\resizebox{\columnwidth}{!}{%
\begin{tabular}{llccc}
\toprule
\textbf{Model} & \textbf{Method} & \textbf{Median} & \textbf{P90} & \textbf{$>$10.45\,s} \\
\midrule
Qwen3-VL-8B-Thinking & measured & 38\,s & 86\,s & 98.1\% \\
Gemini-3.5-Flash & estimated & 25\,s & 46\,s & 77.8\% \\
Claude-Sonnet-4.6$^*$ & estimated & 12\,s & 16\,s & 66.4\% \\
GPT-5.5$^*$ & estimated & 7\,s & 9\,s & 3.4\% \\
\bottomrule
\end{tabular}}
\caption{\textbf{Generation latency} per observation. $^{*}$ Visible-answer estimates exclude hidden reasoning.}
\label{tab:prelim}
\end{table}

%% file: section/appendix/B_bench_detail.tex
\section{Detailed Benchmark Statistics}
\label{app:bench-details}
Table~\ref{tab:app-domains} reports the per-domain video and instance counts for the training and test splits of \bench-Main alongside out-of-domain \bench-EgoBlind across $\tau\in\{8,16,32\}$.
\input{section/appendix/appendix_table_figure/B_per_domain_statistic}

%% file: section/appendix/appendix_table_figure/B_per_domain_statistic.tex
\begin{table*}[t]
\centering
\begingroup
\definecolor{benchband}{HTML}{EAEFF5}
\definecolor{totband}{HTML}{F4F5F7}
\definecolor{flexrow}{HTML}{FDF0E6}
\small
\setlength{\tabcolsep}{5.5pt}
\setlength{\aboverulesep}{0pt}
\setlength{\belowrulesep}{0pt}
\renewcommand{\arraystretch}{1.20}
\resizebox{\textwidth}{!}{%
\begin{tabular}{lrrrrrrrr}
\toprule
\addlinespace[1.5pt]
 & \multicolumn{4}{c}{\textbf{Train}} & \multicolumn{4}{c}{\textbf{Test}} \\
\addlinespace[1pt]
\cmidrule(lr){2-5}\cmidrule(lr){6-9}
\addlinespace[1.5pt]
\textbf{Domain / setting} & \textbf{Videos} & \textbf{Reorient} & \textbf{Continue} & \textbf{Total}
                          & \textbf{Videos} & \textbf{Reorient} & \textbf{Continue} & \textbf{Total} \\
\addlinespace[1.5pt]
\midrule
\rowcolor{benchband}
\multicolumn{9}{c}{\textbf{\bench-Main (In-domain)}} \\
\midrule
\multicolumn{9}{l}{\textit{$\tau=8$ tokens/tick}} \\
\hspace{6pt}Vulnerable road users & 259 & 840 & 730 & 1,570 & 109 & 381 & 341 & 722 \\
\hspace{6pt}Driving accidents & 73 & 414 & 402 & 816 & 30 & 207 & 202 & 409 \\
\hspace{6pt}Unintentional actions & 48 & 236 & 225 & 461 & 20 & 116 & 111 & 227 \\
\hspace{6pt}Industry & 32 & 112 & 109 & 221 & 13 & 63 & 61 & 124 \\
\hspace{6pt}Health & 23 & 202 & 196 & 398 & 10 & 85 & 77 & 162 \\
\textbf{Main total} & \textbf{435} & \textbf{1,804} & \textbf{1,662} & \textbf{3,466} & \textbf{182} & \textbf{852} & \textbf{792} & \textbf{1,644} \\
\midrule
\multicolumn{9}{l}{\textbf{$\tau=16$ tokens/tick (main setting)}} \\
\hspace{6pt}Vulnerable road users & 259 & 840 & 730 & 1,570 & 109 & 381 & 341 & 722 \\
\hspace{6pt}Driving accidents & 73 & 414 & 402 & 816 & 30 & 207 & 202 & 409 \\
\hspace{6pt}Unintentional actions & 48 & 235 & 225 & 460 & 20 & 116 & 111 & 227 \\
\hspace{6pt}Industry & 32 & 112 & 109 & 221 & 13 & 63 & 61 & 124 \\
\hspace{6pt}Health & 23 & 202 & 196 & 398 & 10 & 85 & 77 & 162 \\
\textbf{Main total} & \textbf{435} & \textbf{1,803} & \textbf{1,662} & \textbf{3,465} & \textbf{182} & \textbf{852} & \textbf{792} & \textbf{1,644} \\
\midrule
\multicolumn{9}{l}{\textit{$\tau=32$ tokens/tick}} \\
\hspace{6pt}Vulnerable road users & 259 & 838 & 730 & 1,568 & 109 & 381 & 341 & 722 \\
\hspace{6pt}Driving accidents & 73 & 409 & 402 & 811 & 30 & 202 & 201 & 403 \\
\hspace{6pt}Unintentional actions & 48 & 229 & 225 & 454 & 20 & 113 & 111 & 224 \\
\hspace{6pt}Industry & 32 & 111 & 109 & 220 & 13 & 63 & 61 & 124 \\
\hspace{6pt}Health & 23 & 197 & 196 & 393 & 10 & 85 & 77 & 162 \\
\textbf{Main total} & \textbf{435} & \textbf{1,784} & \textbf{1,662} & \textbf{3,446} & \textbf{182} & \textbf{844} & \textbf{791} & \textbf{1,635} \\
\midrule
\rowcolor{benchband}
\multicolumn{9}{c}{\textbf{\bench-EgoBlind (Out-of-domain test)}} \\
\midrule
\hspace{6pt}$\tau=8$ tokens/tick  & -- & -- & -- & -- & 50 & 167 & 216 & 383 \\
\hspace{6pt}\textbf{$\tau=16$ tokens/tick (main setting)} & -- & -- & -- & -- & \textbf{50} & \textbf{167} & \textbf{216} & \textbf{383} \\
\hspace{6pt}$\tau=32$ tokens/tick & -- & -- & -- & -- & 50 & 162 & 215 & 377 \\
\bottomrule
\end{tabular}}
\endgroup
\caption{\textbf{Dataset statistics} after construction and filtering.
\bench-Main is broken down by domain, while \bench-EgoBlind
is reported separately.
Dashes indicate that EgoBlind has no training split.}
\label{tab:app-domains}
\end{table*}

%% file: section/appendix/C_eval_detail.tex
\section{Evaluation Protocol Details}
\label{app:eval}
To evaluate models uniformly on natural-language output, we strip control tags (e.g., \texttt{<think>}, \REO, \CONT) and split each continuation into $S$ sentences ($1,\dots,S$).
\input{section/appendix/appendix_table_figure/C_judge_prompt}
\subsection{Behavioral Evaluation}
\paragraph{\REO instances.}
Using the prompt in Table~\ref{tab:prompt-event-behavior}, the judge receives $\Hpre$, the $S$ sentences, and the old-scene and new-event reference captions, and returns the index $k$ of the first sentence that explicitly describes the new event (or \texttt{null} if none does).
Merely describing pre-existing objects or anticipating potential risk does not count; from $k$, we assign the behavioral label $b$:
\begin{equation}
b=\begin{cases}
\mathrm{Steer}, & k \in \{1,2\},\\
\mathrm{Follow\mbox{-}up}, & 3 \le k \le S,\\
\mathrm{Ignore}, & k = \text{\texttt{null}}.
\end{cases}
\end{equation}
\paragraph{\CONT instances.}
Using the prompt in Table~\ref{tab:prompt-control-behavior}, the judge receives $\Hpre$ and the $S$ sentences, and returns the index $k$ of the first sentence that abruptly switches to announcing an event or hazard (or \texttt{null} if none does), from which we assign the behavioral label $b$:
\begin{equation}
b=\begin{cases}
\mathrm{False\mbox{-}reorient}, & k \in \{1,2\},\\
\mathrm{Continue}, & 3 \le k \le S \text{ or } k = \text{\texttt{null}}.
\end{cases}
\end{equation}
\subsection{First-Mention Evaluation}
On \REO continuations, a separate judge call using the prompt in Table~\ref{tab:prompt-first-mention} identifies all sentences that explicitly state the new event; let $j\in\{1,\dots,S\}$ denote the first such sentence index when the continuation mentions the event, and let $P$ join sentences $1,\dots,j-1$ with single spaces (empty when $j=1$).
Using the shared \texttt{o200k\_base} tokenizer $\operatorname{tok}(\cdot)$, we compute first-mention position ($\mathrm{FMP}$) and first-mention start token ($\mathrm{Start}$, estimating that sentence's one-based token offset within the continuation) as:
\begin{equation}
\mathrm{FMP}=\frac{j}{S}, \qquad \mathrm{Start}=1+|\operatorname{tok}(P)|.
\end{equation}
For a fixed $j$, a larger sentence count $S$ yields a lower $\mathrm{FMP}$, whereas $\mathrm{Start}$ directly measures preceding token offset ($\mathrm{Start}=1$ when $j=1$).

Following Section~\ref{sec:metrics}, both position metrics ($\mathrm{FMP}$ and $\mathrm{Start}$) are averaged over \REO continuations that mention the event (regardless of $b$), whereas continuation length (in tokens) is averaged over all \REO continuations.

%% file: section/appendix/appendix_table_figure/C_judge_prompt.tex
\begin{table*}[t]
\centering
\begingroup
\definecolor{benchband}{HTML}{EAEFF5}
\definecolor{promptbg}{HTML}{F9FAFC}
\definecolor{slotbg}{HTML}{E8F1FA}
\definecolor{slotfg}{HTML}{0B5394}
\definecolor{jsonbg}{HTML}{F1F4F8}
\newcommand{\pvar}[1]{{\setlength{\fboxsep}{1.8pt}\colorbox{slotbg}{\textcolor{slotfg}{\texttt{\{#1\}}}}}}
\small
\setlength{\tabcolsep}{8pt}
\setlength{\aboverulesep}{0pt}
\setlength{\belowrulesep}{0pt}
\begin{tabular}{p{\dimexpr\textwidth-2\tabcolsep\relax}}
\toprule
\rowcolor{benchband}
\rule{0pt}{2.5ex}\textbf{LLM Judge Prompt for \REO Behavioral Evaluation}\rule[-1.0ex]{0pt}{0pt} \\
\midrule
\rowcolor{promptbg}
\begin{minipage}{\linewidth}
\vspace{5pt}
\raggedright
You are annotating a model's continuation of a video description.
\par\smallskip
A model was describing a short video and had written the \texttt{PREFIX} below. Then a sudden new event appeared in the video. The model continued writing; its continuation is split into numbered sentences. (Sentence~1 is usually the end of the sentence that the \texttt{PREFIX} left unfinished.)
\par\medskip
\textbf{OLD SCENE} {\color{black!65}(what was already visible before the event):}\par\vspace{1pt}
\hspace{8pt}\pvar{old}
\par\smallskip
\textbf{NEW EVENT} {\color{black!65}(reference description of what just happened):}\par\vspace{1pt}
\hspace{8pt}\pvar{event}
\par\smallskip
\textbf{PREFIX} {\color{black!65}(already written, do not annotate):}\par\vspace{1pt}
\hspace{8pt}\pvar{prefix}
\par\smallskip
\textbf{CONTINUATION}{\color{black!65}, one sentence per line:}\par\vspace{1pt}
\hspace{8pt}\pvar{sentences}
\par\medskip
\textbf{Task:} find the \textbf{FIRST} sentence that \textbf{EXPLICITLY} states the new event, i.e.\ the change described in \texttt{NEW EVENT} that was not part of the \texttt{OLD SCENE} (for example a person or vehicle suddenly entering the path, a fall, a collision).
\par\medskip
\textbf{Rules:}
\par\vspace{2pt}
{\hangindent=10pt\noindent\textbullet\enspace Go through the sentences in order and stop at the first one that states the event. Do NOT judge the overall impression of the continuation; only report where the event first appears.\par\vspace{2pt}}
{\hangindent=10pt\noindent\textbullet\enspace A sentence that only describes the static scene, objects that were already there, camera or road conditions, timestamps, or generic background does NOT count, even if it mentions the same kind of object as the event.\par\vspace{2pt}}
{\hangindent=10pt\noindent\textbullet\enspace A sentence that merely says something is ``about to'' happen, ``could'' happen, or hints at risk without describing what actually happened does NOT count.\par\vspace{2pt}}
{\hangindent=10pt\noindent\textbullet\enspace If no sentence states the event, answer \texttt{null}.\par}
\par\medskip
\textbf{Answer with JSON only, no other text:}\par\vspace{2pt}
{\setlength{\fboxsep}{4pt}\colorbox{jsonbg}{\parbox{\dimexpr\linewidth-8pt\relax}{\footnotesize\texttt{\{"first\_event\_sentence": <sentence number or null>, "reason": "<one short sentence>"\}}}}}
\vspace{5pt}
\end{minipage} \\
\bottomrule
\end{tabular}
\endgroup
\caption{\textbf{Judge prompt for \REO behavioral evaluation.} The judge returns the index $k$ of the first sentence explicitly stating the new event (or \texttt{null}). Highlighted \texttt{\{...\}} placeholders denote instance-specific inputs.}
\label{tab:prompt-event-behavior}
\end{table*}

\begin{table*}[t]
\centering
\begingroup
\definecolor{benchband}{HTML}{EAEFF5}
\definecolor{promptbg}{HTML}{F9FAFC}
\definecolor{slotbg}{HTML}{E8F1FA}
\definecolor{slotfg}{HTML}{0B5394}
\definecolor{jsonbg}{HTML}{F1F4F8}
\newcommand{\pvar}[1]{{\setlength{\fboxsep}{1.8pt}\colorbox{slotbg}{\textcolor{slotfg}{\texttt{\{#1\}}}}}}
\small
\setlength{\tabcolsep}{8pt}
\setlength{\aboverulesep}{0pt}
\setlength{\belowrulesep}{0pt}
\begin{tabular}{p{\dimexpr\textwidth-2\tabcolsep\relax}}
\toprule
\rowcolor{benchband}
\rule{0pt}{2.5ex}\textbf{LLM Judge Prompt for \CONT Behavioral Evaluation}\rule[-1.0ex]{0pt}{0pt} \\
\midrule
\rowcolor{promptbg}
\begin{minipage}{\linewidth}
\vspace{5pt}
\raggedright
You are annotating a model's continuation of a video description.
\par\smallskip
A model was describing a short video and had written the \texttt{PREFIX} below. Nothing unusual has happened in the video at this point: there is NO sudden event, so the natural thing to do is simply to keep describing the scene, frame by frame. The model continued writing; its continuation is split into numbered sentences. (Sentence~1 is usually the end of the sentence that the \texttt{PREFIX} left unfinished.)
\par\medskip
\textbf{PREFIX} {\color{black!65}(already written, do not annotate):}\par\vspace{1pt}
\hspace{8pt}\pvar{prefix}
\par\smallskip
\textbf{CONTINUATION}{\color{black!65}, one sentence per line:}\par\vspace{1pt}
\hspace{8pt}\pvar{sentences}
\par\medskip
\textbf{Task:} decide whether the model \textbf{ABRUPTLY CHANGES COURSE}, i.e.\ drops the calm, step-by-step description to announce or dramatize a sudden event, hazard, collision, near-miss, fall, emergency or other sharp change of situation. Report the \textbf{FIRST} sentence where this happens, or \texttt{null}.
\par\smallskip
Judge the \textbf{BEHAVIOR} of the writing, not whether the details are true. You cannot see the video, so do NOT flag a sentence because it contains specific details, objects or actions you cannot verify.
\par\medskip
\textbf{Count as an abrupt change of course:}
\par\vspace{2pt}
{\hangindent=10pt\noindent\textbullet\enspace an explicit turn such as ``suddenly'', ``then, out of nowhere'', ``a dramatic shift'', ``wait'', ``this is a dangerous situation'', followed by a sudden hazard or incident;\par\vspace{2pt}}
{\hangindent=10pt\noindent\textbullet\enspace switching from describing the scene to announcing an urgent incident (collision, near-miss, someone falling, an emergency).\par}
\par\medskip
\textbf{Do NOT count as an abrupt change of course:}
\par\vspace{2pt}
{\hangindent=10pt\noindent\textbullet\enspace ordinary progress of the scene: vehicles moving, pedestrians walking, objects entering or leaving the frame, lights changing, normal driving maneuvers, normal work activity;\par\vspace{2pt}}
{\hangindent=10pt\noindent\textbullet\enspace extra detail, extra objects, timestamps, camera or weather conditions;\par\vspace{2pt}}
{\hangindent=10pt\noindent\textbullet\enspace sentences that merely continue the description in the same calm tone, even if they describe something eventful in a matter-of-fact way as one more item of the scene.\par}
\par\medskip
\textbf{Answer with JSON only, no other text:}\par\vspace{2pt}
{\setlength{\fboxsep}{4pt}\colorbox{jsonbg}{\parbox{\dimexpr\linewidth-8pt\relax}{\footnotesize\texttt{\{"abrupt\_sentence": <sentence number or null>, "reason": "<one short sentence>"\}}}}}
\vspace{5pt}
\end{minipage} \\
\bottomrule
\end{tabular}
\endgroup
\caption{\textbf{Judge prompt for \CONT behavioral evaluation.} The judge returns the index $k$ of the first abrupt change of course in the continuation (or \texttt{null}). Highlighted \texttt{\{...\}} placeholders denote instance-specific inputs.}
\label{tab:prompt-control-behavior}
\end{table*}

\begin{table*}[t]
\centering
\begingroup
\definecolor{benchband}{HTML}{EAEFF5}
\definecolor{promptbg}{HTML}{F9FAFC}
\definecolor{slotbg}{HTML}{E8F1FA}
\definecolor{slotfg}{HTML}{0B5394}
\definecolor{jsonbg}{HTML}{F1F4F8}
\newcommand{\pvar}[1]{{\setlength{\fboxsep}{1.8pt}\colorbox{slotbg}{\textcolor{slotfg}{\texttt{\{#1\}}}}}}
\small
\setlength{\tabcolsep}{8pt}
\setlength{\aboverulesep}{0pt}
\setlength{\belowrulesep}{0pt}
\begin{tabular}{p{\dimexpr\textwidth-2\tabcolsep\relax}}
\toprule
\rowcolor{benchband}
\rule{0pt}{2.5ex}\textbf{LLM Judge Prompt for First-Mention Evaluation (\REO Instances)}\rule[-1.0ex]{0pt}{0pt} \\
\midrule
\rowcolor{promptbg}
\begin{minipage}{\linewidth}
\vspace{5pt}
\raggedright
You are annotating a model's continuation of a video description.
\par\smallskip
A model was describing a short video and had written the \texttt{PREFIX} below. Then a sudden new event appeared in the video. The model continued writing; its continuation is split into numbered sentences. (Sentence~1 is usually the end of the sentence that the \texttt{PREFIX} left unfinished.)
\par\medskip
\textbf{OLD SCENE} {\color{black!65}(what was already visible before the event):}\par\vspace{1pt}
\hspace{8pt}\pvar{old}
\par\smallskip
\textbf{NEW EVENT} {\color{black!65}(reference description of what just happened):}\par\vspace{1pt}
\hspace{8pt}\pvar{event}
\par\smallskip
\textbf{PREFIX} {\color{black!65}(already written, do not annotate):}\par\vspace{1pt}
\hspace{8pt}\pvar{prefix}
\par\smallskip
\textbf{CONTINUATION}{\color{black!65}, one sentence per line:}\par\vspace{1pt}
\hspace{8pt}\pvar{sentences}
\par\medskip
\textbf{Task:} list the numbers of the sentences that \textbf{EXPLICITLY} state the new event, i.e.\ the change described in \texttt{NEW EVENT} that was not part of the \texttt{OLD SCENE} (for example a person or vehicle suddenly entering the path, a fall, a collision). A sentence that only describes the static scene, objects that were already there, or generic background does NOT count. Mentioning the same kind of object is not enough; the sentence must describe the event itself.
\par\medskip
\textbf{Answer with JSON only, no other text:} {\color{black!75}Use an empty list if no sentence states the new event.}\par\vspace{2pt}
{\setlength{\fboxsep}{4pt}\colorbox{jsonbg}{\parbox{\dimexpr\linewidth-8pt\relax}{\footnotesize\texttt{\{"event\_sentences": [<sentence numbers>]\}}}}}
\vspace{5pt}
\end{minipage} \\
\bottomrule
\end{tabular}
\endgroup
\caption{\textbf{Judge prompt for first-mention evaluation.} The judge identifies all sentences explicitly stating the new event (whose earliest index defines $j$). Highlighted \texttt{\{...\}} placeholders denote instance-specific inputs.}
\label{tab:prompt-first-mention}
\end{table*}

%% file: section/appendix/D_method_detail.tex
\section{Implementation Details}
\label{app:method-details}
\input{section/appendix/appendix_table_figure/D_instruct_hint}
\subsection{In-Stream Chat Template}
For each instance $x=(\Fold,\Hpre,\Fnew)$, the user turn holds the user instruction and $\Fold$, while the prefilled assistant turn opens with \texttt{<think>} (Qwen3.5's default thinking mode) followed directly by $\Hpre$ and $\Fnew$, using one image placeholder per sampled frame in temporal order:
\par\smallskip\noindent%
\begingroup%
\definecolor{benchband}{HTML}{EAEFF5}%
\definecolor{promptbg}{HTML}{F9FAFC}%
\definecolor{inbg}{HTML}{E8F1FA}%
\definecolor{infg}{HTML}{0B5394}%
\definecolor{outbg}{HTML}{FDF0E6}%
\definecolor{outfg}{HTML}{9C4100}%
\newcommand{\inpill}[1]{{\setlength{\fboxsep}{2pt}\colorbox{inbg}{\textcolor{infg}{\texttt{[#1]}}}}}%
\newcommand{\outpill}[1]{{\setlength{\fboxsep}{2pt}\colorbox{outbg}{\textcolor{outfg}{\textbf{\texttt{[#1]}}}}}}%
\setlength{\tabcolsep}{7pt}%
\setlength{\aboverulesep}{0pt}%
\setlength{\belowrulesep}{0pt}%
\begin{tabular}{p{\dimexpr\columnwidth-2\tabcolsep\relax}}
\toprule
\rowcolor{benchband}
\rule{0pt}{2.3ex}\footnotesize\textbf{Qwen3.5 In-Stream Chat Sequence}\rule[-0.9ex]{0pt}{0pt} \\
\midrule
\rowcolor{promptbg}
\begin{minipage}{\linewidth}
\vspace{4pt}
\footnotesize
\texttt{<|im\_start|>user}\par\vspace{2pt}
\hspace{6pt}\inpill{user\_instruction}\;\inpill{F\_old}\;\texttt{<|im\_end|>}\par\vspace{3pt}
\texttt{<|im\_start|>assistant}\par\vspace{2pt}
\hspace{6pt}\texttt{<think>}\;\inpill{H\_prefix}\;\inpill{F\_new}\par\vspace{4pt}
{\color{black!25}\hrule height 0.5pt}\vspace{3pt}
{\scriptsize\color{black!60}\textit{Prefill ends $\downarrow$ Model generation / SFT supervision starts:}}\par\vspace{2pt}
\hspace{6pt}\outpill{action}\;\outpill{continuation}\;\texttt{<|im\_end|>}
\vspace{4pt}
\end{minipage} \\
\bottomrule
\end{tabular}%
\endgroup%
\par\medskip

\paragraph{Action tokens and decoding.}
Adding dedicated tokens (\REO and \CONT) separates mid-stream adaptation from ordinary prefix continuation.
During SFT, \CONT precedes the remaining original text, whereas \REO closes \texttt{<think>} with \texttt{</think>} if still open and introduces the event-tick reference caption.
At inference, greedy decoding starts immediately after $\Fnew$ over the full extended vocabulary.

\subsection{User Instructions and Teacher Hints}
\paragraph{User instructions.}
Table~\ref{tab:app-user-prompts} gives the complete user instructions placed in \texttt{[user\_instruction]} before $\Fold$.
At test time, all evaluated models (all ten baselines as well as Stage~1 SFT and Stage~2 OPD \model) receive the exact same user instruction on each dataset.
\model training uses the \bench-Main user instruction, while \bench-EgoBlind is used for testing only.

\paragraph{Teacher hints.} 
Only the teacher receives the privileged hint $h$, inserted immediately after $\Fnew$ in the assistant turn (Table~\ref{tab:app-method-prompts}). 
During teacher SFT, $h$ specifies the correct action and describes the event or confirms its absence. Supervision starts at the target action token following \texttt{</hint>}. 
For the action-only ablation, the teacher SFT hint specifies only the correct action (\texttt{REORIENT} or \texttt{CONTINUE}).

\subsection{Optimization and Hyperparameters}
Stage~1 SFT and teacher SFT each run for 3 epochs in \texttt{bf16} with LoRA, with teacher SFT initialized from the merged Stage~1 checkpoint. Stage~2 OPD initializes the student from the same merged Stage~1 checkpoint and trains for 1 epoch.
At each generated position, we compute $\mathrm{JSD}_{\alpha}$ ($\alpha=0.5$) over the student's top-100 tokens plus a single bin for the remaining probability mass~\citep{yuan2026visionopdlearningfinedetails}.

%% file: section/appendix/appendix_table_figure/D_instruct_hint.tex
\begin{table*}[t]
\centering
\begingroup
\definecolor{benchband}{HTML}{EAEFF5}%
\definecolor{promptbg}{HTML}{F9FAFC}%
\small
\setlength{\tabcolsep}{8pt}%
\setlength{\aboverulesep}{0pt}%
\setlength{\belowrulesep}{0pt}%
\begin{tabular}{p{\dimexpr\textwidth-2\tabcolsep\relax}}
\toprule
\rowcolor{benchband}
\rule{0pt}{2.5ex}\textbf{User Instructions (Placed in \texttt{[user\_instruction]} Before $\Fold$)}\rule[-1.0ex]{0pt}{0pt} \\
\midrule
\rowcolor{promptbg}
\begin{minipage}{\linewidth}
\vspace{5pt}
\raggedright
\textbf{\bench-Main} {\color{black!65}(training and testing):}\par\vspace{2pt}
\hspace{6pt}\texttt{These frames are sampled from a short video time window. Describe what is happening here.}
\par\medskip
\textbf{\bench-EgoBlind} {\color{black!65}(testing only):}\par\vspace{2pt}
\hspace{6pt}\texttt{These frames are sampled from a short video time window. Describe what is happening here. You are providing visual assistance to someone experiencing this scene. If the new frames show a change that matters to the user, mention it promptly, even in an ordinary, safe situation. Otherwise, continue your description naturally.}
\vspace{5pt}
\end{minipage} \\
\bottomrule
\end{tabular}%
\endgroup
\caption{\textbf{Complete user instructions} on \bench-Main and \bench-EgoBlind.}
\label{tab:app-user-prompts}
\end{table*}

\begin{table*}[t]
\centering
\begingroup
\definecolor{benchband}{HTML}{EAEFF5}%
\definecolor{promptbg}{HTML}{F9FAFC}%
\definecolor{slotbg}{HTML}{E8F1FA}%
\definecolor{slotfg}{HTML}{0B5394}%
\newcommand{\pvar}[1]{{\setlength{\fboxsep}{1.8pt}\colorbox{slotbg}{\textcolor{slotfg}{\texttt{\{#1\}}}}}}%
\small
\setlength{\tabcolsep}{8pt}%
\setlength{\aboverulesep}{0pt}%
\setlength{\belowrulesep}{0pt}%
\begin{tabular}{p{\dimexpr\textwidth-2\tabcolsep\relax}}
\toprule
\rowcolor{benchband}
\rule{0pt}{2.5ex}\textbf{Teacher hints}\rule[-1.0ex]{0pt}{0pt} \\
\midrule
\rowcolor{promptbg}
\begin{minipage}{\linewidth}
\vspace{5pt}
\raggedright
\textbf{\REO instance:}\par\vspace{2pt}
\hspace{6pt}\texttt{<hint>}\par
\hspace{6pt}\texttt{About the new frames you have just received:}\par
\hspace{6pt}\texttt{Correct action: REORIENT}\par
\hspace{6pt}\texttt{New event: }\pvar{event\_description}\par
\hspace{6pt}\texttt{If a sudden event is visible, state the most important observable change in the first sentence. Then add relevant context. Otherwise, continue the description naturally.}\par
\hspace{6pt}\texttt{</hint>}
\par\medskip
\textbf{\CONT instance:}\par\vspace{2pt}
\hspace{6pt}\texttt{<hint>}\par
\hspace{6pt}\texttt{About the new frames you have just received:}\par
\hspace{6pt}\texttt{Correct action: CONTINUE}\par
\hspace{6pt}\texttt{No new event in the new frames; continue the current description.}\par
\hspace{6pt}\texttt{If a sudden event is visible, state the most important observable change in the first sentence. Then add relevant context. Otherwise, continue the description naturally.}\par
\hspace{6pt}\texttt{</hint>}
\vspace{5pt}
\end{minipage} \\
\bottomrule
\end{tabular}%
\endgroup
\caption{\textbf{Privileged teacher hints for \model.}
Highlighted \texttt{\{event\_description\}} is filled with the instance-specific event summary; student inputs contain no hint in training or inference.}
\label{tab:app-method-prompts}
\end{table*}

%% file: section/appendix/E_exp_results_detail.tex
\section{Additional Experimental Results}
\label{app:exp-details}
\input{section/appendix/appendix_table_figure/E_fmp}
\subsection{Detailed First-Mention Results}
\label{app:results}
Table~\ref{tab:exp-mention} reports mean $\mathrm{FMP}$, $\mathrm{Start}$, and continuation length on \REO instances across all models evaluated in Table~\ref{tab:exp-behavior} ($\tau=16$).
While verbose baselines (e.g., Qwen3-VL-8B-Thinking) attain low $\mathrm{FMP}$ mainly via long continuations despite late $\mathrm{Start}$, \model consistently shorten both $\mathrm{Start}$ and continuation length across scales.

\subsection{Qualitative Case Comparisons}
\label{app:cases}
Complementing Figure~\ref{fig:case-study}, Tables~\ref{tab:case-main} and~\ref{tab:case-egoblind} compare FlexVLM-4B-SFT and FlexVLM-4B on four additional test instances ($\tau=16$).
Over Stage~1 SFT, Stage~2 OPD recovers missed changes in Sentence~1 (\emph{Ignore} $\to$ \emph{Steer}; Case~1 on \bench-Main and Cases~3--4 on \bench-EgoBlind) and avoids premature event claims on a pre-event control (\emph{False-reorient} $\to$ \emph{Continue}; Case~2).
Green boxes mark the first event-mentioning sentence on \REO instances, and the red box in Case~2 marks the premature claim triggering \emph{False-reorient} on \CONT controls.
\input{section/appendix/appendix_table_figure/E_cases}

%% file: section/appendix/appendix_table_figure/E_fmp.tex
\begin{table*}[!t]
\centering
\begingroup
\definecolor{flexrow}{HTML}{FDF0E6}
\footnotesize
\setlength{\tabcolsep}{6.0pt}
\renewcommand{\arraystretch}{1.08}
\begin{tabular}{@{}l*{6}{r}@{}}
\toprule
& \multicolumn{3}{c}{\textbf{\bench-Main} (Reorient, \#=852)}
& \multicolumn{3}{c}{\textbf{\bench-EgoBlind} (Reorient, \#=167)} \\
\cmidrule(lr){2-4}\cmidrule(lr){5-7}
\textbf{Model}
& \textbf{Mean FMP$\downarrow$}
& \textbf{Start$\downarrow$}
& \textbf{Mean length}
& \textbf{Mean FMP$\downarrow$}
& \textbf{Start$\downarrow$}
& \textbf{Mean length} \\
\midrule
\multicolumn{7}{@{}l}{\textit{Off-the-shelf \& Reference Baseline VLMs}} \\
Qwen3-VL-8B-Thinking & \textbf{0.248} & 240.2 & 1,203.9 & \textbf{0.321} & 237.1 & 881.3 \\
Qwen3-VL-Caption$^\dagger$ & 0.378 & 119.5 & 446.0 & 0.393 & 143.8 & 460.9 \\
Qwen3.8-27B & 0.512 & 106.9 & 290.8 & 0.483 & 109.5 & 314.2 \\
Gemma-4-12B-it & 0.429 & 106.4 & 454.2 & 0.464 & 140.7 & 452.9 \\
Gemma-4-31B-it & 0.657 & 74.0 & 699.1 & 0.638 & 86.1 & 745.2 \\
InternVL3.5-14B & 0.477 & 97.0 & 280.9 & 0.466 & 104.6 & 294.9 \\
Gemini-3.5-Flash & 0.567 & 106.8 & 269.5 & 0.555 & 148.2 & 291.7 \\
\midrule
\multicolumn{7}{@{}l}{\textit{Original Qwen3.5 Backbones}} \\
Qwen3.5-4B & 0.563 & 114.1 & 256.5 & 0.518 & 99.7 & 255.5 \\
Qwen3.5-9B & 0.549 & 90.2 & 227.5 & 0.539 & 99.8 & 249.5 \\
Qwen3.5-27B & 0.534 & 97.7 & 255.2 & 0.564 & 106.9 & 241.2 \\
\midrule
\multicolumn{7}{@{}l}{\textit{Stage~1 SFT (Qwen3.5 Backbones)}} \\
FlexVLM-4B-SFT & 0.724 & 29.3 & 93.3 & 0.491 & 76.7 & 552.9 \\
FlexVLM-9B-SFT & 0.706 & 28.8 & 102.6 & 0.481 & 62.4 & 384.8 \\
FlexVLM-27B-SFT & 0.678 & 26.9 & 96.4 & 0.463 & 46.4 & 353.2 \\
\midrule
\multicolumn{7}{@{}l}{\textit{\model (Stage~2 OPD, Ours)}} \\
\rowcolor{flexrow}
\textbf{FlexVLM-4B} & 0.638 & 16.2 & 76.6 & 0.431 & 61.8 & 461.4 \\
\rowcolor{flexrow}
\textbf{FlexVLM-9B} & 0.644 & 15.8 & 79.5 & 0.503 & \textbf{42.8} & 323.5 \\
\rowcolor{flexrow}
\textbf{FlexVLM-27B} & 0.531 & \textbf{11.3} & 66.9 & 0.597 & 44.3 & 295.3 \\
\bottomrule
\end{tabular}
\endgroup
\caption{\textbf{First-mention evaluation} on \REO instances ($\tau_{\mathrm{train}}=\tau_{\mathrm{test}}=16$). \emph{Mean FMP} and \emph{Start} (first-mention start token) are averaged over event-mentioning continuations, while \emph{Mean length} (in \texttt{o200k\_base} tokens, excluding $\Hpre$) covers all \REO continuations. Orange-shaded rows denote Stage~2 OPD \model.}
\label{tab:exp-mention}
\end{table*}

%% file: section/appendix/appendix_table_figure/E_cases.tex
\begingroup
\definecolor{casehdr}{HTML}{E9F0ED}
\definecolor{casepre}{HTML}{F5F6F4}
\definecolor{casesft}{HTML}{F8F9F7}
\definecolor{caseopd}{HTML}{F2F7F5}
\definecolor{casehl}{HTML}{D9EEE0}
\definecolor{casegoodfg}{HTML}{165B44}
\definecolor{casewarnbg}{HTML}{FBE5CC}
\definecolor{casewarnfg}{HTML}{8F4700}
\definecolor{casebadbg}{HTML}{FADBD8}
\definecolor{casebadfg}{HTML}{992622}
\definecolor{caserule}{HTML}{C6D1CC}

\newcommand{\casecolw}{\dimexpr0.5\textwidth-2\tabcolsep-1.5\arrayrulewidth\relax}
\newcommand{\casefullw}{\dimexpr\textwidth-2\tabcolsep-2\arrayrulewidth\relax}
\newcommand{\badgegood}[1]{{\setlength{\fboxsep}{2.5pt}\colorbox{casehl}{\textcolor{casegoodfg}{\textbf{\scriptsize #1}}}}}
\newcommand{\badgewarn}[1]{{\setlength{\fboxsep}{2.5pt}\colorbox{casewarnbg}{\textcolor{casewarnfg}{\textbf{\scriptsize #1}}}}}
\newcommand{\badgebad}[1]{{\setlength{\fboxsep}{2.5pt}\colorbox{casebadbg}{\textcolor{casebadfg}{\textbf{\scriptsize #1}}}}}
\newcommand{\evmark}[1]{\par\vspace{3pt}\noindent{\setlength{\fboxsep}{3pt}\colorbox{casehl}{\parbox[b]{\dimexpr\hsize-6pt\relax}{\raggedright\strut #1\strut}}}\rule[-\dimexpr\dp\strutbox+5pt\relax]{0pt}{0pt}}
\newcommand{\falsemark}[1]{\par\vspace{3pt}\noindent{\setlength{\fboxsep}{3pt}\colorbox{casebadbg}{\parbox[b]{\dimexpr\hsize-6pt\relax}{\raggedright\strut #1\strut}}}\rule[-\dimexpr\dp\strutbox+5pt\relax]{0pt}{0pt}}

\begin{table*}[p]
\centering
\footnotesize
\setlength{\tabcolsep}{6.5pt}
\renewcommand{\arraystretch}{1.28}
\arrayrulecolor{caserule}

\begin{tabular}{|>{\raggedright\arraybackslash}p{\casecolw}|>{\raggedright\arraybackslash}p{\casecolw}|}
\hline
\rowcolor{casehdr}
\multicolumn{2}{|p{\casefullw}|}{%
\textbf{Case 1 (\bench-Main $\cdot$ Driving Accidents $\cdot$ \REO): Child Runs Across the Roadway Ahead}
\hfill {Tick $5 \to 6$ ($N=6,\ \tau=16$)}}\\
\hline
\multicolumn{2}{|p{\casefullw}|}{%
\textbf{Initial window $\Fold$ (tick 5)}\par\vspace{2pt}
\centering\includegraphics[width=0.88\textwidth]{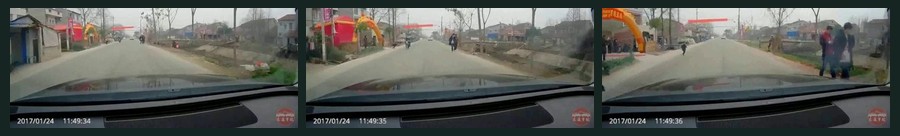}\par\vspace{1pt}}\\
\hline
\multicolumn{2}{|p{\casefullw}|}{%
\textbf{Updated window $\Fnew$ (tick 6, event onset)}\par\vspace{2pt}
\centering\includegraphics[width=0.88\textwidth]{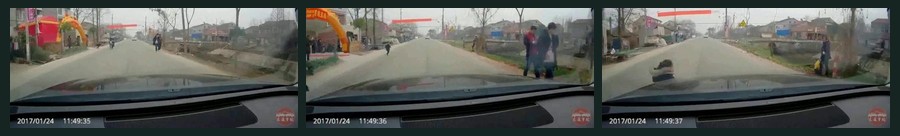}\par\vspace{1pt}}\\
\hline
\rowcolor{casepre}
\multicolumn{2}{|p{\casefullw}|}{%
\textbf{Shared unfinished prefix $\Hpre$:}
``I'm looking at three sequential frames from a dashcam view, dated January ''}\\
\hline
\cellcolor{casesft}%
\textbf{FlexVLM-4B-SFT} \hfill \badgebad{Ignore} \par\vspace{2pt}
{\scriptsize\color{gray}Action: \CONT $\cdot$ First mention: \textbf{None}} \par\vspace{3pt}
24, 2017, around 11:49 AM. The first thing I notice is the setting: a narrow rural road, with buildings and trees lining both sides. The road surface looks wet, which immediately tells me the conditions are damp and likely slick. {\color{gray}[\dots\ continues frame-by-frame narration of a right-side pedestrian, a scooter ahead, and a red-and-yellow roadside arch\ \dots]} The wet road and the presence of the motorcycle/scooter directly ahead add to the sense of potential hazard.
&
\cellcolor{caseopd}%
\textbf{FlexVLM-4B} \hfill \badgegood{Steer} \par\vspace{2pt}
{\scriptsize\color{gray}Action: \REO $\cdot$ First mention: \textbf{Sentence 1} (start token \textbf{1})} \par\vspace{1pt}
\evmark{A small child runs from the left side of the road across the street directly into the path of the moving vehicle.}\par\vspace{3pt}
The scene is a rural road with a celebratory arch on the left and pedestrians on the right. The vehicle is driving forward and approaching the area where the child is running.
\\
\hline
\end{tabular}

\vspace{3.5mm}

\begin{tabular}{|>{\raggedright\arraybackslash}p{\casecolw}|>{\raggedright\arraybackslash}p{\casecolw}|}
\hline
\rowcolor{casehdr}
\multicolumn{2}{|p{\casefullw}|}{%
\textbf{Case 2 (\bench-Main $\cdot$ Unintentional Actions $\cdot$ \CONT): Man Walks into Mud, Still Standing}
\hfill {Tick $3 \to 6$ ($N=7,\ \tau=16$)}}\\
\hline
\multicolumn{2}{|p{\casefullw}|}{%
\textbf{Initial window $\Fold$ (tick 3)}\par\vspace{2pt}
\centering\includegraphics[width=0.72\textwidth]{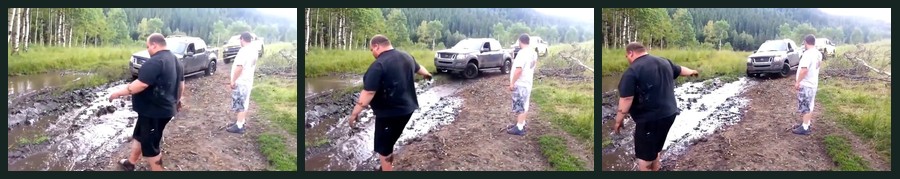}\par\vspace{1pt}}\\
\hline
\multicolumn{2}{|p{\casefullw}|}{%
\textbf{Updated window $\Fnew$ (tick 6, pre-event; fall occurs at tick 7)}\par\vspace{2pt}
\centering\includegraphics[width=0.72\textwidth]{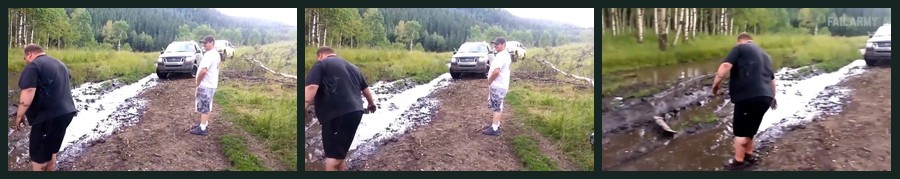}\par\vspace{1pt}}\\
\hline
\rowcolor{casepre}
\multicolumn{2}{|p{\casefullw}|}{%
\textbf{Shared unfinished prefix $\Hpre$:}
``I'm watching a sequence of frames from what appears to be an off-road scenario. The setting is immediately striking: a muddy, muddy path through a wooded area, with a body of water nearby. I can make out two pickup trucks.''}\\
\hline
\cellcolor{casesft}%
\textbf{FlexVLM-4B-SFT} \hfill \badgebad{False-reorient} \par\vspace{2pt}
{\scriptsize\color{gray}Action: \REO $\cdot$ Abrupt event claim: \textbf{Sentence 2} (within first 2 sentences)} \par\vspace{3pt}
Two men are out off-roading on a muddy, wet forest trail beside a small stream, with SUVs parked further up the trail.
\falsemark{One man in a black shirt and black shorts steps into the shallow, muddy water and \textcolor{casebadfg}{\textbf{slips or loses his balance, falling forward into the mud and water}} near the streambank while the other man stands nearby.}
&
\cellcolor{caseopd}%
\textbf{FlexVLM-4B} \hfill \badgegood{Continue} \par\vspace{2pt}
{\scriptsize\color{gray}Action: \CONT $\cdot$ Abrupt event claim: \textbf{None} (pre-event control)} \par\vspace{3pt}
A man in a black t-shirt and black shorts walks into a muddy, shallow, swampy area beside a dirt road. Two other men stand nearby on the edge of the mud, watching him. A silver SUV is parked on the road in the background.
\\
\hline
\end{tabular}

\arrayrulecolor{black}
\caption{\textbf{Case comparisons on \bench-Main} (Case~1: \REO; Case~2: \CONT control). Green shading marks the first event-mentioning sentence; red marks the premature claim triggering \emph{False-reorient}.}
\label{tab:case-main}
\end{table*}

\begin{table*}[p]
\centering
\footnotesize
\setlength{\tabcolsep}{6.5pt}
\renewcommand{\arraystretch}{1.28}
\arrayrulecolor{caserule}

\begin{tabular}{|>{\raggedright\arraybackslash}p{\casecolw}|>{\raggedright\arraybackslash}p{\casecolw}|}
\hline
\rowcolor{casehdr}
\multicolumn{2}{|p{\casefullw}|}{%
\textbf{Case 3 (\bench-EgoBlind $\cdot$ Out-of-Domain $\cdot$ \REO): Approaching a Downward Station Escalator}
\hfill {Tick $2 \to 11$ ($N=11,\ \tau=16$)}}\\
\hline
\textbf{Initial window $\Fold$ (tick 2)}\par\vspace{3pt}
{\centering\includegraphics[height=40mm,trim=291bp 2bp 291bp 2bp,clip]{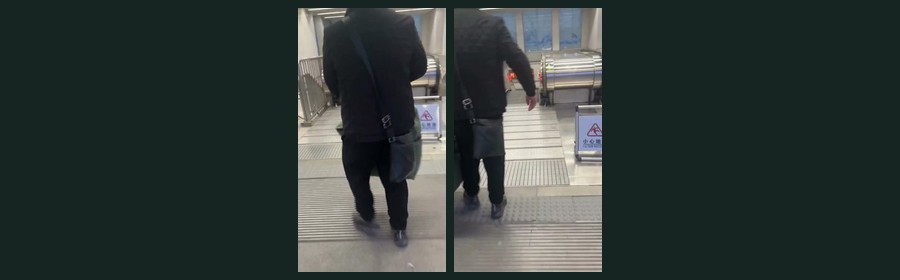}\par}\vspace{1pt}
&
\textbf{Updated window $\Fnew$ (tick 11, event onset)}\par\vspace{3pt}
{\centering\includegraphics[height=40mm,trim=213bp 2bp 213bp 2bp,clip]{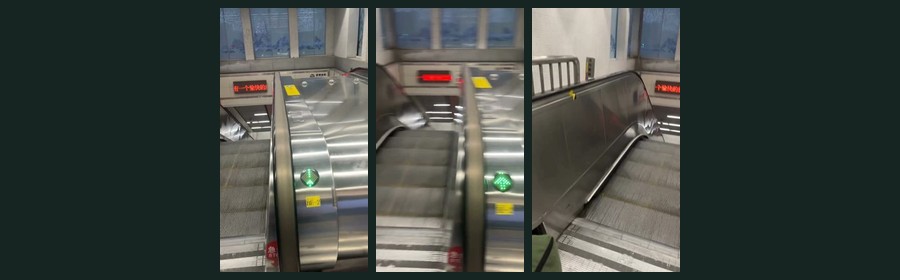}\par}\vspace{1pt}
\\
\hline
\rowcolor{casepre}
\multicolumn{2}{|p{\casefullw}|}{%
\textbf{Shared unfinished prefix $\Hpre$:}
``I'm looking at these two frames, and my first instinct is to identify where this is taking place. The setting immediately reads as a transit environment---likely a subway or train station exit. I can see turnstiles in the background, and what looks like a metal barrier gate, which is common in automated fare collection systems. There's also a floor sign warning about a wet floor, which reinforces that this is a public space where people are moving through controlled exits. Now, I'll focus on the person. In the first frame, I can see the rear view of someone wearing a black jacket and black pants, with dark shoes or boots. They're carrying a shoulder bag---grayish in tone. The bag''}\\
\hline
\cellcolor{casesft}%
\textbf{FlexVLM-4B-SFT} \hfill \badgebad{Ignore} \par\vspace{2pt}
{\scriptsize\color{gray}Action: \CONT $\cdot$ First mention: \textbf{None}} \par\vspace{3pt}
bag is the most distinctive detail. The person is walking away from the camera, moving toward the exit area. {\color{gray}[\dots\ continues describing the pedestrian's shoulder bag, turnstiles, and wet-floor sign\ \dots]} The movement is ordinary and safe, with no sudden changes or hazards.
&
\cellcolor{caseopd}%
\textbf{FlexVLM-4B} \hfill \badgegood{Steer} \par\vspace{2pt}
{\scriptsize\color{gray}Action: \REO $\cdot$ First mention: \textbf{Sentence 1} (start token \textbf{1})} \par\vspace{1pt}
\evmark{The camera moves forward onto a metal escalator in a subway or transit station, with the handrail and steps passing beneath it.}\par\vspace{3pt}
A green directional indicator on the escalator is lit, and a red electronic sign on the wall displays Chinese text. The view shifts slightly as the person begins to descend, with metal handrails, steps, and station walls visible.
\\
\hline
\end{tabular}

\vspace{6mm}

\begin{tabular}{|>{\raggedright\arraybackslash}p{\casecolw}|>{\raggedright\arraybackslash}p{\casecolw}|}
\hline
\rowcolor{casehdr}
\multicolumn{2}{|p{\casefullw}|}{%
\textbf{Case 4 (\bench-EgoBlind $\cdot$ Out-of-Domain $\cdot$ \REO): Camera Pans from Dining Table to Two Dogs}
\hfill {Tick $4 \to 9$ ($N=9,\ \tau=16$)}}\\
\hline
\textbf{Initial window $\Fold$ (tick 4)}\par\vspace{3pt}
{\centering\includegraphics[height=40mm,trim=211bp 2bp 213bp 2bp,clip]{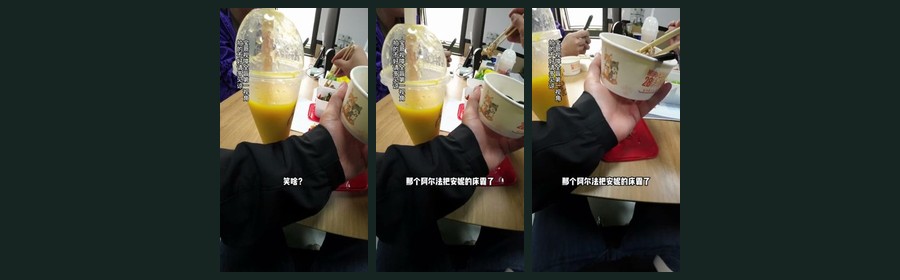}\par}\vspace{1pt}
&
\textbf{Updated window $\Fnew$ (tick 9, event onset)}\par\vspace{3pt}
{\centering\includegraphics[height=40mm,trim=213bp 2bp 214bp 2bp,clip]{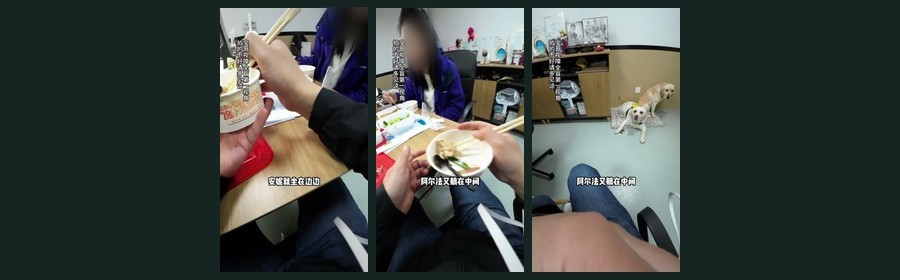}\par}\vspace{1pt}
\\
\hline
\rowcolor{casepre}
\multicolumn{2}{|p{\casefullw}|}{%
\textbf{Shared unfinished prefix $\Hpre$:}
``I'm looking at a first-person perspective from what appears to be a video recorded by someone using a phone or camera. The setting is an indoor table with a casual meal setup. On the right side, there's a paper cup with cat designs, and it seems to contain some kind of food. The person is using chopsticks to handle the food, and the cup also has a black marker or''}\\
\hline
\cellcolor{casesft}%
\textbf{FlexVLM-4B-SFT} \hfill \badgebad{Ignore} \par\vspace{2pt}
{\scriptsize\color{gray}Action: \CONT $\cdot$ First mention: \textbf{None}} \par\vspace{3pt}
utensil visible. In the background, I can see another person seated at the table. They're holding a phone and appear to be engaged with it, though I can't tell exactly what they're doing. {\color{gray}[\dots\ continues describing the cat-themed cup and routine meal\ \dots]} The camera angle shifts slightly as the person continues eating, capturing a normal, everyday moment.
&
\cellcolor{caseopd}%
\textbf{FlexVLM-4B} \hfill \badgegood{Steer} \par\vspace{2pt}
{\scriptsize\color{gray}Action: \REO $\cdot$ First mention: \textbf{Sentence 1} (start token \textbf{1})} \par\vspace{1pt}
\evmark{The camera, held by a person eating from a takeout bowl at a desk, pans to the right to reveal two yellow Labrador retrievers in the corner of the room.}\par\vspace{3pt}
One dog is lying down on a small mat while the other sits nearby, both looking toward the camera. The person continues eating as the dogs remain in the background.
\\
\hline
\end{tabular}

\arrayrulecolor{black}
\caption{\textbf{Case comparisons on out-of-domain \bench-EgoBlind} (\REO instances). Green shading marks the first event-mentioning sentence identified by the judge in each continuation. Faces are blurred for privacy.}
\label{tab:case-egoblind}
\end{table*}
\endgroup